\documentclass[aps,twocolumn,prb,floatfix,showpacs,lengthcheck,citeautoscript,superscriptaddress,nobibnotes,longbibliography]{revtex4-2}
\usepackage{amsmath}
\usepackage{amssymb}
\usepackage{graphicx}
\usepackage{bm}
\usepackage{color,soul}
\usepackage{braket}
\usepackage[dvipsnames,svgnames,table]{xcolor}
\usepackage{times}
\usepackage{MnSymbol}
\usepackage{appendix}

\usepackage[makeroom]{cancel}
\usepackage{bbold}
\usepackage{babel}
\usepackage{hyperref}
\usepackage{orcidlink}
\usepackage{lipsum}

\definecolor{titles}{rgb}{0.,0.24,0.51}

\hypersetup{
pdfstartview={FitH},
colorlinks=true,    
linkcolor=NavyBlue, 
citecolor=NavyBlue,   
filecolor=NavyBlue, 
urlcolor=NavyBlue   
}

\DeclareMathOperator{\Tr}{Tr}
\begin{document}

\title{Local St\v{r}eda Approach to Many-Body Polarization in Interacting Thouless Pumps}

\author{Lucila {Peralta Gavensky}\,\orcidlink{0000-0002-5598-7303}}
\email{lucila.peralta@ib.edu.ar}
\affiliation{Center for Nonlinear Phenomena and Complex Systems, Universit\'e Libre de Bruxelles, CP 231, Campus Plaine, B-1050 Brussels, Belgium}
\affiliation{International Solvay Institutes, 1050 Brussels, Belgium}
\affiliation{Centro At\'omico Bariloche and Instituto Balseiro, Comisi\'on Nacional de Energ\'ia
At\'omica (CNEA) - Universidad Nacional de Cuyo (UNCUYO), 8400 Bariloche, Argentina.}

\author{Anton A. Markov\,\orcidlink{0000-0002-3639-9098}}
\affiliation{Center for Nonlinear Phenomena and Complex Systems, Universit\'e Libre de Bruxelles, CP 231, Campus Plaine, B-1050 Brussels, Belgium}
\affiliation{International Solvay Institutes, 1050 Brussels, Belgium}

\author{Andrey~M.~Nikishin}
\affiliation{Russian Quantum Center, Moscow 121205, Russia}
\affiliation{Moscow Institute of Physics and Technology, Institutsky lane 9, Dolgoprudny,   141700}
\author{Nathan Goldman\,\orcidlink{0000-0002-0757-7289}}
\affiliation{Center for Nonlinear Phenomena and Complex Systems, Universit\'e Libre de Bruxelles, CP 231, Campus Plaine, B-1050 Brussels, Belgium}
\affiliation{International Solvay Institutes, 1050 Brussels, Belgium}
\affiliation{Laboratoire Kastler Brossel, Coll\`ege de France, CNRS, ENS-Universit\'e PSL, Sorbonne Universit\'e, 11 Place Marcelin Berthelot, 75005 Paris, France}

\author{Pablo S. Cornaglia\,\orcidlink{0000-0003-4991-6573}}
\email{pablo.cornaglia@ib.edu.ar}
\affiliation{Centro At\'omico Bariloche and Instituto Balseiro, Comisi\'on Nacional de Energ\'ia
At\'omica (CNEA) - Universidad Nacional de Cuyo (UNCUYO), 8400 Bariloche, Argentina.}
\affiliation{Instituto de Nanociencia y Nanotecnolog\'ia (INN-Bariloche), Consejo Nacional de Investigaciones Cient\'ificas y T\'ecnicas (CONICET), Argentina.}


\begin{abstract}
The quantized charge transported by a Thouless pump is usually accessed through dynamical probes, such as time-integrated currents or center-of-mass displacements. Here we show that it is encoded in the equilibrium density of a single unit cell in the bulk, through its response to a static spatial deformation of the pumping coordinate, resolving in real space a global thermodynamic relation due to Niu. This local St\v{r}eda response defines a real-space marker of the pumped charge: integrated over a complete cycle, it yields the many-body Chern number, while partial-cycle integrals in inequivalent unit cells resolve the polarization contributions associated with different bonds. We demonstrate these features in the interacting Rice-Mele-Hubbard model, opening the way to site-resolved measurements of pumped charge and polarization in quantum-engineered platforms. The same St\v{r}eda approach also provides a route to a Green's function formulation of the response. A controlled Wigner-Moyal expansion yields an exact decomposition of the many-body Chern number into a Green's-function winding number $N_3[\bm{\mathrm{G}}]$, previously proposed to capture changes in many-body polarization, and additional many-body contributions, so far overlooked in one dimension. Deep in the Mott regime, we find $N_3[\bm{\mathrm{G}}]=-2$ while no charge is pumped, an explicit example in which Green's-function invariants fail to capture the pumped charge.

\end{abstract}
\date{\today}
\maketitle
\section{Introduction}\label{SecI}

In his seminal work, Thouless showed that an adiabatic and time-periodic variation of the parameters governing a one-dimensional insulating system can transport a quantized amount of charge over each cycle, without requiring an external bias~\cite{Thouless1983}. The quantization has a topological origin: over a complete period, the transported charge is given by a Chern number associated with the family of instantaneous many-body ground states traced out along the pumping path~\cite{Thouless1983,Niu1984,Citro2023}. In the language of the modern theory of polarization, the same phenomenon is described by the change in many-body polarization over a complete cycle, with the polarization expressed in terms of the many-body Berry phase~\cite{KingSmith1993,Vanderbilt1993,Resta1994,Resta1998,Aligia1999,Watanabe2018,Resta2007,Vanderbilt2018}.
With open boundary conditions, this bulk topology is accompanied by the appearance and evolution of edge-localized states, providing a direct manifestation of the bulk-boundary correspondence~\cite{Hatsugai2016}. As the pumping cycle progresses, these states evolve through the bulk gap and cross the chemical potential. In the parametric adiabatic limit, such crossings are reflected in discontinuities of the derivative of the instantaneous polarization~\cite{Hatsugai2016,Kuno2020}. At finite driving rates, the pumping appears instead as a continuous net displacement of the center of mass. This dynamical signature has been experimentally observed in ultracold atomic gases, photonic waveguides, and mechanical settings~\cite{Kraus2012,Verbin2015,Lohse2016,Nakajima2016,Lu2016,Grinberg2020}, including nonlinear and interacting systems~\cite{Jurgensen2021,Jurgensen2023,Walter2023,Viebahn2024,Huang2026}. These measurements rely on a slow time-periodic drive, and their accuracy is limited by nonadiabatic effects~\cite{Citro2023}.

Interestingly, the pumped charge need not be inferred from a dynamical measurement. One can instead consider a static, but spatially varying pumping coordinate,
\begin{equation}
   \xi\rightarrow\xi(x)=\xi-\alpha x,
    \label{twist_cont}
\end{equation}
and ask how the equilibrium density changes under this deformation (see, for example, Sec. 1.1.3 of Ref.~\cite{Vanderbilt2018} and Ref.~\cite{Zhao2021}). Niu~\cite{Niu1994} formally showed that the pumped charge $Q_p$ can be determined from a thermodynamic response to such a spatial dilation, including in the presence of interactions, as
\begin{equation}
Q_p=C=\int_0^{2\pi} d\xi
\left.\frac{\partial n(\xi)}{\partial\alpha}\right|_{\mu},
\label{Streda_Niu}
\end{equation}
where $n$ denotes the average particle density, $\mu$ the zero-temperature chemical potential and $C$ the many-body Chern number. Thus, the charge transported in a complete cycle can be obtained from an equilibrium susceptibility rather than from time-dependent observables. For noninteracting models, the pumping coordinate can be promoted to a synthetic momentum, embedding the one-dimensional pump in a two-dimensional Hall description~\cite{Qi2008}. In this dimensional extension, the spatial deformation in Eq.~\eqref{twist_cont} acts as an effective magnetic field, and the resulting density response in Eq.~\eqref{Streda_Niu} becomes the analogue of the St\v{r}eda response~\cite{Kapustin2020,Asaga2021,Yatsugi2022,Streda1982,Streda1983,Widom1982}. Despite its conceptual appeal, this thermodynamic route to Thouless pumping has received comparatively little attention, and many of its consequences remain unexplored.

In this work, rather than considering the spatially averaged density in Eq.~\eqref{Streda_Niu}, we resolve the St\v{r}eda response in real space, at the level of individual bulk unit cells. The resulting local St\v{r}eda response has three distinctive features. First, it is a thermodynamic susceptibility, which requires neither a time-dependent drive nor control over nonadiabatic corrections. Second, it is a real-space marker of the pumped charge: integrated over a complete cycle, the response of any bulk unit cell yields the many-body Chern number, with finite-size corrections that decay exponentially with system size, as we demonstrate numerically for the interacting Rice-Mele-Hubbard chain. In contrast to previously introduced real-space markers for Thouless pumps~\cite{Hayward2021,Skyes2021}, our marker is itself a physical observable, given by the response of the local density to a controlled spatial deformation, and it remains well defined in correlated phases. Third, its partial-cycle integrals resolve the polarization currents through individual bonds, which correspond to inequivalent Berry phase formulations of the polarization~\cite{Watanabe2018}. For each unit-cell partition, the cell-resolved St\v{r}eda response gives the charge transported across the corresponding intercell bonds as a bulk equilibrium susceptibility. The average over partitions reproduces the unit-cell independent polarization change, given by the standard Berry phase~\cite{KingSmith1993,Vanderbilt1993} and many-body position operator formulations~\cite{Resta1998}.

Since the density is a single-particle observable, the local St\v{r}eda response can be expressed exactly in terms of the full single-particle Green's function. We derive this formulation using a Wigner-Moyal expansion, extending the semiclassical treatment of Ref.~\cite{Zhao2021} to interacting systems and providing a quantum-mechanical framework for describing the density response to an inhomogeneous perturbation. This approach offers a natural setting for examining previous Green's-function descriptions of many-body polarization. In particular, Ref.~\cite{Nourafkan2013} expressed the change of polarization over a complete pumping cycle in terms of a three-dimensional winding number of the single-particle Green's function, 
\begin{align}
\notag
    N_3[\bm{\mathrm{G}}]=&\frac{1}{8\pi^2}\!\!\int dk \!\!\int\!\!dz e^{z0^{+}}\!\!\!\!\int_0^{2\pi} \!\!d\xi\\
    \quad & \times\textrm{tr}\Big[\bm{\mathrm{G}}^{-1}\partial_z \bm{\mathrm{G}}\,\bm{\mathrm{G}}^{-1}\partial_{\xi}\bm{\mathrm{G}}^{}\bm{\mathrm{G}}^{-1}\partial_k \bm{\mathrm{G}}-(\xi \leftrightarrow k)\Big],
    \label{N3}
    \end{align}
where $\bm{\mathrm{G}}(k,\xi,z)$ is the Fourier transform of the zero-temperature Matsubara Green's function to complex frequency $z=\mu+i\omega'$ and crystal momentum $k$ at fixed pumping coordinate $\xi$, and the trace runs over all internal degrees of freedom. Equation~\eqref{N3} is the pumping counterpart of the Ishikawa-Matsuyama invariant for the Hall conductance~\cite{Ishikawa1986,Volovik2009}, with one crystal momentum replaced by the pumping coordinate. It reduces to the Chern number in the noninteracting limit. With interactions, $ N_3[\bm{\mathrm{G}}]$ is determined by both the poles and zeros of the Green's function~\cite{Gurarie2011,Essin2011,Wagner2023,Blason2023,Zhao2023} and can change when zeros cross the chemical potential, without any closing of the many-body gap. For the two-dimensional Hall response, there is ample evidence that such Green's function invariants need not capture the full many-body Chern number in correlated phases~\cite{He2016,PeraltaGavensky2023,Blason2023,Zhao2023,Bollmann2024,Markov2026}. For quantized many-body polarization changes in one dimension, an explicit demonstration of this discrepancy has, to our knowledge, been lacking.
Our approach fills this gap. In the spirit of Ref.~\cite{PeraltaGavensky2023}, we split the density into the Luttinger count and the Luttinger integral~\cite{Luttinger1960,Abrikosov1963} and
derive an exact, nonperturbative decomposition of the many-body Chern number into $N_3[\bm{\mathrm{G}}]$ and additional contributions, together with sufficient conditions for the latter to vanish. We then numerically evaluate the many-body Chern number, $N_3[\bm{\mathrm{G}}]$, and the St\v{r}eda responses of the Luttinger count and the Luttinger integral in the Rice-Mele-Hubbard chain. In the Mott regime, we find $N_3[\bm{\mathrm{G}}]=-2$ while no charge is pumped ($C=0$), providing an explicit example in which $N_3[\bm{\mathrm{G}}]$ fails to describe changes in many-body polarization of a one-dimensional interacting system. 

\subsection*{Outline}

The article is organized as follows. In Sec.~\ref{SecII}, we first revisit the two-dimensional picture of noninteracting one-dimensional Thouless pumps, viewing the pumping coordinate as a synthetic momentum coordinate. This provides a useful physical picture for the density response in Eq.~\eqref{Streda_Niu} and makes transparent why it is naturally identified with a St\v{r}eda response. We then turn to interacting pumps, for which Niu established the connection between pumped charge and static density response, requiring a finite many-body gap but no two-dimensional interacting parent. Building on this result, we formulate the response locally in real space and discuss how partial-cycle integrals retain information about the polarization contributions associated with different bonds. In Sec.~\ref{SecIII}, we benchmark the resulting local marker in the spinful Rice-Mele-Hubbard model and study its behavior upon introducing interactions. In Sec.~\ref{SecIV}, we develop a Green's-function formulation of the St\v{r}eda response using a Wigner-Moyal expansion. We show it reduces to the Berry curvature expression for the polarization change in the noninteracting limit, and, by decomposing the density into its Luttinger constituents, we obtain the exact relation between the many-body Chern number $C$ and $N_3[\bm{\mathrm{G}}]$. Finally, in Sec.~\ref{SecV}, we discuss how these corrections naturally emerge in the Rice-Mele-Hubbard pump deep in the Mott regime, where a single edge branch of Green's function zeros yields $N_3[\bm{\mathrm{G}}]\neq C$. Section~\ref{SecVI} summarizes our results and presents an outlook.

\section{From Thouless pumping to a local St\v{r}eda response}\label{SecII}

\subsection{The two-dimensional picture of the one-dimensional pump: $\alpha$-deformation as a synthetic magnetic field}\label{SecIIA}
The connection between Thouless pumping and the quantum Hall effect can be formulated by interpreting the cyclic parameter of the pump as a synthetic dimension. Consider a one-dimensional noninteracting system described by a family of single-particle Hamiltonians that depends periodically on a parameter $\xi$,
\begin{equation}
\hat h(\xi)=\sum_{ij}\hat c_i^\dagger h_{ij}(\xi)\hat c_j,
\qquad
h_{ij}(\xi+2\pi)=h_{ij}(\xi).
\end{equation}

\begin{figure}[t]
    \centering    \includegraphics[width=0.8\columnwidth]{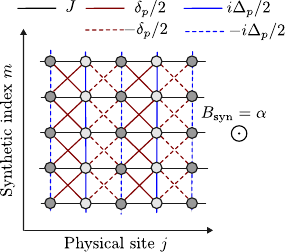}
    \caption{ 
    Two-dimensional parent Hamiltonian built from the noninteracting Rice-Mele model $\hat{h}(\xi)$ in Eq.~\eqref{H_rice-mele}, as prescribed by Eq.~\eqref{h2D_real}. The bonds in the synthetic direction carry complex hopping amplitudes; the legend specifies the amplitudes in the positive direction along the synthetic axis. Sites with different colors indicate the alternating on-site energies $\pm \Delta_0$.  The Bloch bands are topologically nontrivial with $C_{\beta} = \pm 1 $ per spin when $|\Delta_0|<|\Delta_p|$. The $\alpha$ deformation is equivalent to the insertion of a homogeneous synthetic magnetic field $B_{\textrm{syn}}$ in the $(j,m)$ plane.}
    \label{RM_mapping_fig}
\end{figure}

Identifying $\xi$ with a synthetic quasimomentum and 
$\hat{c}_i \equiv \hat c_{i,\xi}$, the family $\hat{h}(\xi)$ defines the Bloch decomposition of a two-dimensional parent system~\cite{Qi2008},
\begin{equation}
\hat h_{\mathrm{2D}}=\int_0^{2\pi}\frac{d\xi}{2\pi}\hat{h}(\xi).
\label{h2D_bloch}
\end{equation}
Introducing a real-space coordinate $m$ along the synthetic direction, with
\begin{equation}
\hat c_{i,\xi}=\sum_m e^{im\xi}\hat c_{i,m},
\end{equation}
and expanding the $\xi$-dependent matrix elements in Fourier components,
\begin{equation}
   h_{ij}(\xi) =  \sum_l e^{il\xi} h_{ij}^{(l)},\qquad h_{ij}^{(l)} = \int_{0}^{2\pi}\frac{d\xi}{2\pi}e^{-il\xi}h_{ij}(\xi),
\end{equation}
the parent Hamiltonian takes the real-space form
\begin{equation}
\hat h_{\mathrm{2D}}=\sum_{ij}\sum_{m,l}h_{ij}^{(m-l)}
\hat c_{i,m}^\dagger\hat c_{j,l}.
\label{h2D_real}
\end{equation}
Thus, the Fourier components $h_{ij}^{(m-l)}$ correspond to hopping processes between sites separated by $m-l$ along the synthetic dimension. Figure~\ref{RM_mapping_fig} illustrates this mapping for the Rice-Mele model, showing how the parameter dependence of the one-dimensional Hamiltonian [Eq.~\eqref{H_rice-mele}] generates hopping along the synthetic dimension.

The Thouless pumping protocol is implemented by driving the synthetic quasimomentum at a constant rate,
\begin{equation}
\xi(t)=\xi+\Omega t.
\label{thouless_protocol}
\end{equation}

In the real-space representation, this amounts to the Peierls substitution
\begin{equation}
    h_{ij}^{(m-l)}\rightarrow e^{i\Omega t(m-l)}h_{ij}^{(m-l)},
\end{equation}
along the synthetic direction. For a periodic synthetic dimension, the same process can be interpreted as the insertion of a time-dependent Aharonov-Bohm flux. One complete pumping cycle ($\Omega T=2\pi$) corresponds to the insertion of one flux quantum per synthetic site,  therefore recovering the Laughlin picture of charge 
pumping.

With periodic boundary conditions also imposed along the physical direction, the parent system has the geometry of a two-dimensional torus. Provided that the one-dimensional system remains gapped throughout the pumping cycle, the corresponding two-dimensional system is insulating, and its quantized Hall response determines the pumped charge. In particular, the charge transported during one cycle is given by 
\begin{equation}
    Q_p = C = \frac{1}{2\pi}\sum_{\beta\in\textrm{occ}}\int_0^{2\pi}d\xi\int_{\mathrm{BZ}}dk \mathcal{F}_{\beta}(\xi,k),
    \label{C_noint}
\end{equation}
where
\begin{equation}
    \mathcal{F}_\beta(\xi,k) =i \left(\langle \partial_{\xi} u_{\beta }|\partial_k u_{\beta }\rangle-\langle \partial_{k} u_{\beta }|\partial_{\xi} u_{\beta }\rangle\right),
\end{equation}
is the Berry curvature of the $\beta$-th occupied band and where $|u_{\beta }\rangle\equiv |u_{\beta}(k,\xi)\rangle$ denotes the corresponding periodic Bloch state with crystal momentum $k$. The Chern number $C$ in Eq.~\eqref{C_noint} is the noninteracting reduction of the more general many-body formulation of the invariant~\cite{Niu1984}.

Interestingly, the same two-dimensional parent system also provides a purely static St\v{r}eda-type route to the Hall response. Instead of driving the synthetic dimension with an electric field [Eq.~\eqref{thouless_protocol}], we introduce a weak spatial deformation of the cyclic parameter,
\begin{equation}
h_{ij}(\xi)
\rightarrow
h_{ij}\left(
\xi-\alpha\frac{x_i+x_j}{2}
\right),
\label{bond-twist}
\end{equation}
which is the lattice analog of Eq.~\eqref{twist_cont}. In the two-dimensional representation, this is equivalent to the Peierls substitution
\begin{equation}
h_{ij}^{(m-l)}
\rightarrow
h_{ij}^{(m-l)}
\exp\left[
-i\alpha\left(\frac{x_i+x_j}{2}\right)(m-l)
\right].
\label{Peierls}
\end{equation}
Thus, the spatial deformation realizes a Landau-gauge vector potential corresponding to a uniform synthetic magnetic field piercing the effective $(x,m)$ plane, with field strength proportional to $\alpha$.

The Thouless and the coordinate pumps [Eqs.~\eqref{thouless_protocol} and~\eqref{bond-twist}] can be summarized  as a single Peierls substitution
\begin{eqnarray}
h^{(m-l)}_{ij}\to e^{i (m-l)A_{ij}(t)}h^{(m-l)}_{ij},\\
A_{ij}(t)=\Omega t-\alpha\,\frac{x_i+x_j}{2},
\label{Aij_both}
\end{eqnarray}
where $A_{ij}$ plays the role of a vector potential along the synthetic dimension.
Its time dependence describes a uniform synthetic electric field of strength $\Omega$, and its dependence on the physical coordinate describes a uniform synthetic magnetic field of strength $\alpha$. When both parameters are finite, the phase in Eq.~\eqref{Aij_both} describes a traveling modulation.

The corresponding two-dimensional density is obtained by integrating the one-dimensional density over the synthetic Brillouin zone,
\begin{equation}
    n_{\mathrm{2D}}=\int_0^{2\pi} \frac{d\xi}{2\pi} n(\xi),
\end{equation}
where $n(\xi)$ denotes the ground-state density of $\hat{h}(\xi)$ in the presence of the $\alpha$ modulation and for $\Omega=0$. The pumped charge can therefore be obtained via the St\v{r}eda relation~\cite{Streda1982,Streda1983,Widom1982}
\begin{equation}
    Q_p = C= 2\pi \frac{\partial n_{\mathrm{2D}}}{\partial \alpha}\Bigg\rvert_{\mu}=\int_0^{2\pi}d\xi\frac{\partial n(\xi)}{\partial \alpha}\Bigg\rvert_{\mu}.
\end{equation}
In contrast to the Thouless pump protocol in Eq.~\eqref{thouless_protocol}, which probes the Hall response dynamically through a synthetic electric field, this relation determines the same response from the equilibrium density susceptibility to the spatial twist $\alpha$.

While the two-dimensional Hall interpretation developed above is particularly transparent for noninteracting systems, the relation between the pumped charge and the static density response extends to interacting systems, as formally established by Niu~\cite{Niu1994}. This extension requires the many-body ground state to remain separated from excited states by a finite gap throughout the pumping cycle.

\subsection{Local cell-resolved St\v{r}eda response and polarization contributions}\label{SecIIB}

In this work, we further resolve the density response within individual unit cells. Denoting by $n(R_\nu,\xi)$ the dimensionless occupation of orbital $\nu$ in cell $R$, we introduce the cell-averaged density
\begin{equation}
\label{averaged_cell_density}
n^{\mathrm{cell}}(R,\xi)=\frac{1}{L_s}\sum_{R_\nu\in \mathrm{cell}} n(R_\nu,\xi),
\end{equation}
where $L_s$ is the unit-cell length. We then define the local St\v{r}eda marker as
\begin{equation}
\mathcal{C}^{\mathrm{cell}}(R)\equiv\int_0^{2\pi}d\xi\,\left.\frac{\partial n^{\mathrm{cell}}(R,\xi)}{\partial\alpha}\right|_{\alpha=0}.
\label{local_Streda}
\end{equation}

For a gapped system with short-range hoppings and interactions, the density response is local up to exponentially small corrections. Consequently, sufficiently far from the boundaries, the local response is insensitive to the finite size of the chain. In particular, the full-cycle local St\v{r}eda marker approaches the bulk Chern number,
\begin{equation}
\mathcal{C}^{\mathrm{cell}}(R_\mathrm{bulk}) = \mathcal{C}^{}(R_\mathrm{bulk})\rightarrow C,    
\label{bulk_limit_C}
\end{equation}
independently of the choice of unit-cell partition, while deviations from quantization occur near the boundaries.

The full-cycle response, however, does not resolve how the pumped charge is built up during the cycle. To retain this information, we consider the partial-cycle local density response in a bulk cell,
\begin{equation}
    Q^{\mathrm{cell}}(R_\mathrm{bulk},\xi_f) \equiv \int_0^{\xi_f}d\xi\,\left.\frac{\partial n^{\mathrm{cell}}(R_\mathrm{bulk},\xi)}{\partial\alpha}\right|_{\alpha=0},
    \label{def_partial_cycle}
\end{equation}
which keeps track of the charge accumulated up to an arbitrary value $\xi_f$ of the pumping parameter and recovers the local St\v{r}eda marker at the end of the cycle, $ Q^{\mathrm{cell}}(R_\mathrm{bulk},2\pi)=\mathcal{C}(R_\mathrm{bulk})$. As we argue below, this accumulated response is closely related to the change in polarization along the same portion of the cycle.
To make this connection, we introduce a bulk polarization field $P^{\mathrm{cell}}(R,\xi)$, associated with the same unit-cell coarse-graining. For a slowly varying deformation, $\alpha L_s\ll1$, the local polarization is approximately obtained by freezing the homogeneous polarization at the local value of the pumping parameter. Thus,
\begin{equation}
P^{\mathrm{cell}}(R,\xi)\simeq \mathcal{P}^{\mathrm{cell}}(\xi-\alpha L_s R),
\label{frozen_P}
\end{equation}
where $\mathcal{P}^{\mathrm{cell}}(\xi)$ denotes the homogeneous polarization, defined with the chosen unit-cell coarse-graining. In the bulk, the bound charge in the chosen cells is related to the spatial variation of the local polarization field according to~\cite{Jackson1999,Zhao2021}
\begin{equation}
n^{\mathrm{cell}}(R,\xi)-n_0^{\mathrm{cell}} = -\frac{1}{L_s}\partial_R P^{\mathrm{cell}}(R,\xi),
\label{bound_charge_P}
\end{equation}
where $n^{\mathrm{cell}}_0$ is the cell-averaged density in the absence of the $\alpha$ modulation. Applying this relation to any cell deep in the bulk, and using  Eq.~\eqref{frozen_P}, we arrive at
\begin{equation}
\left. \frac{\partial n^{\mathrm{cell}}(R_{\mathrm{bulk}},\xi)} {\partial\alpha}
\right|_{\alpha=0} = \partial_\xi \mathcal{P}^{\mathrm{cell}}(\xi).
\end{equation}

Thus, the microscopic local St\v{r}eda response admits an interpretation in terms of the $\xi$-derivative of the polarization field associated with the chosen unit-cell coarse-graining. Integrating the local response over only part of the pumping cycle, we arrive at
\begin{equation}
Q^{\mathrm{cell}}(R_{\mathrm{bulk}},\xi_f)=\Delta \mathcal{P}^{\mathrm{cell}}(\xi_f) = \mathcal{P}^{\mathrm{cell}}(\xi_f)-\mathcal{P}^{\mathrm{cell}}(0) .
\label{partial_local_Streda}
\end{equation}
We stress that, unlike the full-cycle marker in Eq.~\eqref{local_Streda}, the partial-cycle response in Eqs.~\eqref{def_partial_cycle} and~\eqref{partial_local_Streda} depends on the choice of unit-cell coarse-graining, since different partitions place the boundaries between cells on different bonds. By the continuity equation, the resulting change in coarse-grained polarization is related to the charge current flowing across the corresponding inter-cell boundary in a dynamical realization. Thus, although the present construction is purely static, the partial-cycle response retains real-space information about the different polarization currents discussed in Ref.~\cite{Watanabe2018}. The full-cycle transported charge is independent of this choice, whereas the partial-cycle response retains information beyond the Chern number, resolving the evolution of polarization through the cycle and its real-space distribution.

\section{Benchmarking the local St\v{r}eda response in the Rice-Mele-Hubbard model}\label{SecIII}

\subsection{Model and interaction-driven pumping}

As a concrete illustration of the approach, we will consider the spinful Rice-Mele Hamiltonian~\cite{Rice1982} with local Hubbard interactions at half-filling,
\begin{equation}
    \hat{H}(\xi)=\hat{h}(\xi)+ U\sum_j \hat{n}_{j\uparrow}\hat{n}_{j\downarrow},
    \label{H_rice-mele_U}
\end{equation}
where 
\begin{eqnarray}
\notag
    \hat{h}(\xi) &=&
    \sum_{j,\sigma} [J + (-1)^j\delta(\xi)]
    (\hat{c}^{\dagger}_{j+1,\sigma} \hat{c}^{}_{j\sigma}+ \hat{c}^{\dagger}_{j\sigma} \hat{c}^{}_{j+1,\sigma})\\
    & &+ \sum_{j,\sigma} \Delta(\xi)(-1)^{j}
    \hat{c}^{\dagger}_{j\sigma} \hat{c}^{}_{j\sigma} ,
    \label{H_rice-mele}
\end{eqnarray}
and the periodic dependence of the parameters is taken as
\begin{eqnarray}
\notag
\delta(\xi)&=&\delta_p\cos(\xi),\\
\Delta(\xi)
&=& \Delta_0+\Delta_p\sin(\xi).
\label{parameters_notwist}
\end{eqnarray}

\begin{figure}[t]
    \centering\includegraphics[width=\columnwidth]{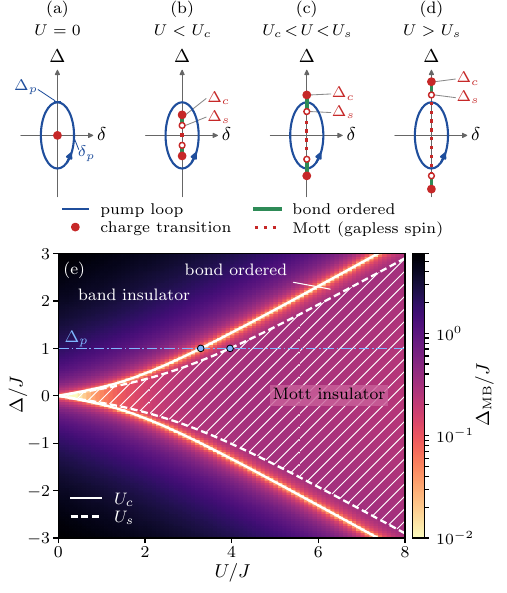}
    \caption{$\mathrm{(a)-(d)}$ Schematic illustration of the pumping loops (blue contours) in the $(\delta, \Delta)$ parameter space. Panel $\mathrm{(a)}$ shows the noninteracting system. Panels $\mathrm{(b)-(d)}$ show increasing interaction strengths: $\mathrm{(b)}$ the pumping loop encloses the region connected to the band insulator phase ($U<U_{c}$), $\mathrm{(c)}$ it crosses the bond-ordered insulator phase ($U_{c}<U<U_{s}$); and $\mathrm{(d)}$ it intersects the Mott insulating segment at $\Delta=\pm\Delta_p$. Filled red circles mark the critical points associated with the charge transition $\Delta = \pm \Delta_{c}$, while open red circles mark those associated with the spin transition $\Delta = \pm \Delta_{s}$. The dotted red lines indicate the gapless spin sector of the MI in the thermodynamic limit, and the green lines delimit the BOI phase. Panel $\mathrm{(e)}$ shows the many-body neutral gap $\Delta_{\mathrm{MB}}$, calculated for an $8$-site ring with periodic boundary conditions, as a function of $U/J$ and $\Delta/J$ along the line $\delta=0$. The solid white lines indicate the BI-BOI transition at $U_{c}$, while the white dashed lines indicate the BOI-MI transition at $U_{s}$, determined using the method of Ref.~\cite{Torio2001}. The diagonally hatched region marks the MI phase.}
    \label{RM_loops_MBgap}
\end{figure}

\begin{figure*}[t]
    \centering\includegraphics[width=\textwidth]{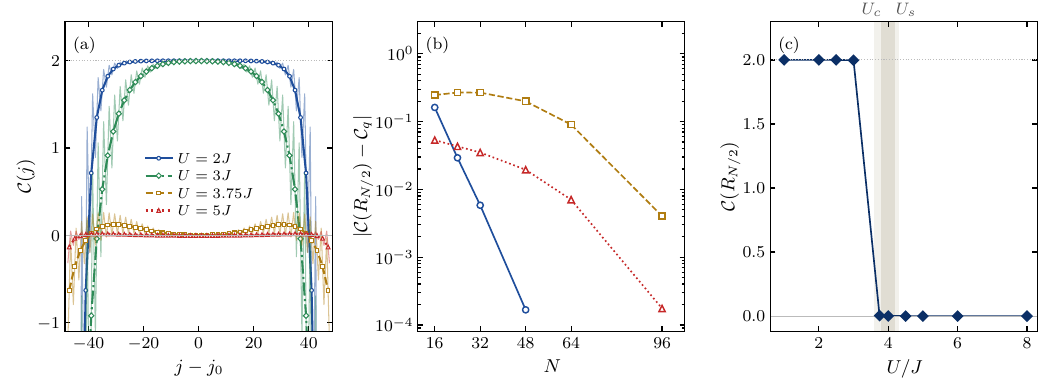}
    \caption{St\v{r}eda marker at a fixed gradient $\alpha=5\times10^{-3}$ in an open chain for a pumping loop centered at the origin ($\Delta_0=0$), with $\delta_p=\Delta_p/2=0.5J$. 
    $(a)$ Single site (thin lines) and  cell averaged (thick lines with symbols) markers for $N=96$ sites and four values of the Hubbard interaction $U$; $j_0$ is the chain midpoint. 
    $(b)$ Deviation of the marker of the central cell, $\mathcal{C}(R_{N/2})$, from its quantized value $\mathcal{C}_q$  as a function of $N$.  
    $(c)$ $\mathcal{C}(R_{N/2})$ as a function of $U$ for $N=96$. The shaded region marks the bond-ordered phase $U_c<U<U_s$, with $U_c=(3.7\pm 0.1)J$ and $U_s=(4.25 \pm 0.05)J$ obtained by extrapolating to $N\to\infty$ the level crossings of rings of 6, 8, 10, and 12 sites at $\xi=\pi/2$ (see text). The lighter shaded regions indicate the uncertainty in the extrapolation. 
    }
    \label{RM_benchmark}
\end{figure*}
The model described above realizes a Thouless pump as the parameters $\delta(\xi)$ and $\Delta(\xi)$ trace a closed loop in the $(\delta,\Delta)$ plane while keeping the many-body gap open; see Fig.~\ref{RM_loops_MBgap}. The topological properties of this model and their evolution with Hubbard interactions at half filling have been studied in detail in Refs.~\cite{Nakagawa2018,Bertok2022}, and the Rice-Mele-Hubbard pump has been experimentally realized in ultracold-atom systems~\cite{Walter2023,Viebahn2024}. In the noninteracting limit, the gap closes only at the origin $(\delta,\Delta)=(0,0)$, so that a loop enclosing this point realizes a nontrivial pump with $Q_p = C = 2$~\cite{Citro2023}. In the presence of Hubbard interactions, the single point at which the many-body gap closes in the noninteracting system splits into two critical points along the line $\delta=0$ at $\Delta = \pm \Delta_{c}$ for a finite system~\cite{Bertok2022,Kumar2026}. These crossings signal the transition from the band insulator (BI), which is adiabatically connected to the noninteracting limit, to an intermediate bond-ordered insulating (BOI) phase~\cite{Fabrizio1999,Torio2001}. In the thermodynamic limit, the BOI is characterized by spontaneous bond dimerization and has a finite gap above its ground-state manifold, which becomes twofold degenerate. At fixed $U$, further reducing $|\Delta|$ drives a second transition at $\Delta = \pm \Delta_{s}$, where the Mott-insulating (MI) phase emerges, characterized by a spin gap closing in the thermodynamic limit. Figure~\ref{RM_loops_MBgap}(a)--(d) illustrates how the same pumping loop intersects this interaction-dependent phase structure for different values of $U$. We define $U_{c}$ and $U_{s}$ as the interaction strengths at which the BI-BOI and BOI-MI phase boundaries, respectively, intersect the chosen pumping loop. The different phases are further illustrated in Fig.~\ref{RM_loops_MBgap}$\mathrm{(e)}$, which shows the many-body neutral gap $\Delta_{\mathrm{MB}}$ calculated for an $8$-site ring geometry, as a function of $U/J$ and $\Delta/J$ along $\delta =0 $. The BOI-MI phase boundary is obtained using the method of Ref.~\cite{Torio2001}. We note that for the finite system considered here, the many-body gap remains small but finite throughout the interval $-\Delta_{c}<\Delta<\Delta_{c}$.

For the pumping loop shown in Fig.~\ref{RM_loops_MBgap}(a)--(d), increasing the interaction strength drives an evolution of the pumped charge. For $U<U_{c}$ the loop lies in the BI regime enclosing both critical points at $\Delta = \pm \Delta_c$, so that $Q_p=C=2$ as in the noninteracting case. For $U>U_c$ both critical points lie outside the loop and the finite-size many-body Chern number vanishes, $C=0$~\cite{Bertok2022}. In the thermodynamic limit, however, the loop crosses the BOI or MI phases at $\delta=0$, encountering either a two-fold degenerate ground state or a gapless spin sector, respectively. Thus, the ground-state gap condition underlying the topological protection of the pump is lost~\cite{Thouless1983,Niu1984}. Nevertheless, finite-size calculations and experiments can exhibit nearly quantized transport over initial pumping cycles~\cite{Bertok2022,Viebahn2024}, even though this behavior need not persist in the thermodynamic limit~\cite{Kumar2026}.

\subsection{Local St\v{r}eda marker and its finite-size scaling}

 To probe this interaction-driven transition using the local St\v{r}eda response, we introduce the $\alpha$ modulation by modifying the Hamiltonian parameters in Eq.~\eqref{parameters_notwist} according to Eq.~\eqref{bond-twist} 
\begin{eqnarray}
\notag
\delta_{j+1/2}(\xi,\alpha)&=&\delta_p
\cos\left(\xi -\alpha\left(j-j_0+1/2\right)\right),\\
\Delta_j(\xi,\alpha)
&=&\Delta_0+\Delta_p\sin(\xi-\alpha (j-j_0)).
\label{twisted_RM}
\end{eqnarray}
Here, the sites of the open chain are labeled $j=0,\ldots,N-1$ and  $j_0 = (N-1)/2$ denotes the chain center.

Integrating the resulting equilibrium density response to this modulation over a full cycle of $\xi$ gives the spatially resolved local St\v{r}eda marker. We stress that for a finite system with a nondegenerate ground state and a nonzero many-body gap throughout the cycle, the integrated response is tied to the finite-size many-body Chern number, which jumps from $C=2$ to $C=0$ at $U=U_c$. The convergence of the local marker with system size $N$, however, depends on the behavior of the bulk excitations in the thermodynamic limit. In the BI regime, the bulk gap remains finite as $N\rightarrow\infty$, implying a finite correlation length. Consequently, the influence of boundaries on the bulk density response is exponentially suppressed with distance from them, leading to exponential convergence of the marker. By contrast, in the MI regime, the spin gap closes in this limit at the two points in the cycle, $\xi=\pi/2$ and $\xi=3\pi/2$, where the dimerization vanishes. Through spin-charge coupling, the gapless spin sector also affects the density response, giving rise to algebraic finite-size corrections despite the finite single-particle gap~\cite{Aligia2004}. For this reason, in our calculations we do not take the limit $\alpha\to0$ at fixed $N$, and keep $\alpha$ finite instead ($\alpha = 5\times 10^{-3}$). 
The spatial modulation restricts the vanishing of the dimerization to isolated nodes, which move along the chain with $\xi$. For the value of $\alpha$ and the system sizes analyzed below, $\alpha N<\pi$, and the chain contains at most a single node. A local spin gap opens away from a node, restricting the critical region to a finite width set by $\alpha$. This cuts off the algebraic finite-size corrections, and a rapid convergence, exponential or faster, is recovered once $N$ exceeds that width. These considerations motivate taking  the limit $N\to \infty$ and $\alpha\to 0$ simultaneously, while keeping $\alpha N$ fixed, with $0< \alpha N<\pi$ (see Appendix~\ref{ap:alpha} for details). The numerical results at finite $\alpha$ are understood as an estimate of the bulk St\v{r}eda response in this limit.

The ground-state densities of the open chains are computed with the density-matrix renormalization group (DMRG)~\cite{White1992,Schollwock2011}, using the ITensor library~\cite{Fishman2022}, with bond dimensions up to 600 and a truncation cutoff of $10^{-14}$.

Figure~\ref{RM_benchmark}$\mathrm{(a)}$ shows the spatial profile of the local St\v{r}eda marker for a loop centered at the origin, with $\delta_p=\Delta_p/2=0.5J$, and several values of the interaction strength $U$ in a chain of $N=96$ sites. For $U=2\,J$ and $U=3\,J$, both in the BI regime ($U<U_c \simeq 3.7\,J$), the marker exhibits a bulk plateau close to $C=Q_p=2$, with boundary deviations becoming more pronounced at the larger interaction strength. For $U=3.75\,J$, in the BOI regime, and $U=5\,J$, in the MI regime, the bulk marker is instead nearly zero. Figure~\ref{RM_benchmark}$\mathrm{(b)}$ shows the deviation of the central cell marker from its corresponding quantized value as a function of system size. For $U<U_c$, the deviation follows a clear exponential decay over the range of system sizes considered, appearing as a straight line in the semilogarithmic plot. In the BOI and MI regimes the curves exhibit a more pronounced curvature, indicating a different finite-size scaling. In particular, for $U=5\,J$ in the MI regime, the convergence is consistent with the faster-than-exponential decay discussed in Appendix~\ref{ap:alpha}. Finally, Fig.~\ref{RM_benchmark}$\mathrm{(c)}$ shows the central cell marker as a function of $U/J$ for $N=96$. It exhibits a sharp jump from a value close to $2$ to nearly $0$ as $U$ crosses $U_c$. The shaded region marks the BOI interval $U_c < U < U_s$, with its boundaries estimated from many-body level crossings on a ring~\cite{Torio2001}.

\subsection{Partial-cycle St\v{r}eda response and bond-resolved polarizations}

\begin{figure}[b]
    \centering
    \includegraphics[width=\columnwidth]{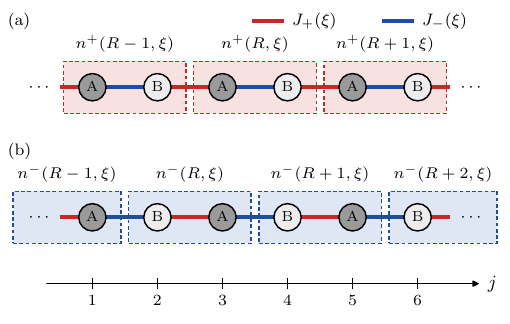}
    \caption{Two choices of unit-cell partition for the Rice-Mele-Hubbard model in Eq.~\eqref{H_rice-mele_U}. The physical sites $j$ and the bond pattern are unchanged. Only the assignment of the cell coordinate $R$ is shifted. $(a)$ Partition $+$, defining the cell-resolved density $n^{+}(R,\xi)$. $(b)$ Partition $-$, defining $n^{-}(R,\xi)$. The $A$ orbitals have on-site energies $-\Delta(\xi)$ and the $B$ orbitals $+\Delta(\xi)$. The intercell bonds have hopping amplitude $J_{\pm}(\xi)=J \pm \delta(\xi)$ in partition $\pm$.}
    \label{scheme_partitions}
\end{figure}

Interestingly, as discussed in Sec.~\ref{SecIIB}, the partial-cycle integral of the local St\v{r}eda response,  defined in Eq.~\eqref{def_partial_cycle}, resolves the evolution of polarization throughout the pumping cycle, providing additional information beyond the full-cycle Chern number. In the Rice-Mele model, the resulting response $Q^{\pm}(R_{\mathrm{bulk}},\xi_f)$ depends on the choice of unit-cell partition, since the two conventions assign the alternating bonds $J_{\pm}(\xi)=J\pm\delta(\xi)$  differently as intracell and intercell bonds (see Fig.~\ref{scheme_partitions}). 
For each partition, we evaluate the partial-cycle St\v{r}eda responses in a bulk unit cell. Importantly, in sufficiently large systems, this response becomes independent of the cell position within the bulk. We also consider their average,
\begin{equation}
    \overline{Q}(R_{\mathrm{bulk}},\xi_f) = \frac{Q^{+}(R_{\mathrm{bulk}},\xi_f)+Q^{-}(R_{\mathrm{bulk}},\xi_f)}{2},
    \label{average_partial_Streda}
\end{equation}
which removes the dependence on the unit-cell convention.

To compare these responses with the polarization evolution, we consider the charge transferred across bulk bonds as the pumping coordinate $\xi_f$ varies, in the presence of a finite spatial modulation, $\alpha=0.005$. 
The change of the charge to the left of a bond in the bulk defines a corresponding bond-resolved polarization change, up to integer jumps produced by electron transfers between the two ends of the chain.
We consider the bond at the center of the chain, between sites $N/2-1$ and $N/2$, which separates two cells of partition $-$, and its two neighbors, which bound the central cell of partition $+$. For $N$ a multiple of four, we have
\begin{align}
    \Delta\mathcal{P}^{-}(\xi_f) &= -\sum_{j=0}^{N/2-1}\delta n(j,\xi_f), \label{eq:deltaP_minus}\\
    \Delta\mathcal{P}^{+}(\xi_f) &= -\frac{1}{2}\left[\sum_{j=0}^{N/2-2}\delta n(j,\xi_f)+\sum_{j=0}^{N/2}\delta n(j,\xi_f)\right], \label{eq:deltaP_plus}
\end{align}
where $\delta n(j,\xi_f)=n(j,\xi_f)-n(j,0)$ and we used the average of the two cuts in $\Delta\mathcal{P}^{+}(\xi_f)$.
By analogy with Eq.~\eqref{average_partial_Streda}, we also define the partition independent average polarization change\,\footnote{The conventional open-chain polarization change can instead be defined from the variation of the dipole moment, $\Delta \mathcal{P}^{\mathrm{dip}}(\xi_f) = \frac{1}{N}\sum_{j=0}^{N-1} x_j \delta n(j,\xi_f)$. Both definitions encode the same smooth bulk polarization evolution, but encode edge-to-edge charge transfers differently. In the dipole definition, the jumps are not exactly quantized at finite size, and their deviations from integer values vanish algebraically as $1/N$. In the cut-based definition used here, the jumps are integer valued up to exponentially small finite-size corrections.}
\begin{equation}
   \Delta\mathcal{P}=(\Delta\mathcal{P}^{+}+\Delta\mathcal{P}^{-})/2. 
\label{eq:averageDP}
\end{equation}
The cut-based polarization exhibits integer jumps whenever charge is transferred between the two edges of the chain. To compare it with the partial-cycle St\v{r}eda response, we subtract these accumulated integer contributions and follow the resulting continuous polarization branch.

\begin{figure}[t]
    \centering
    \includegraphics[width=\columnwidth]{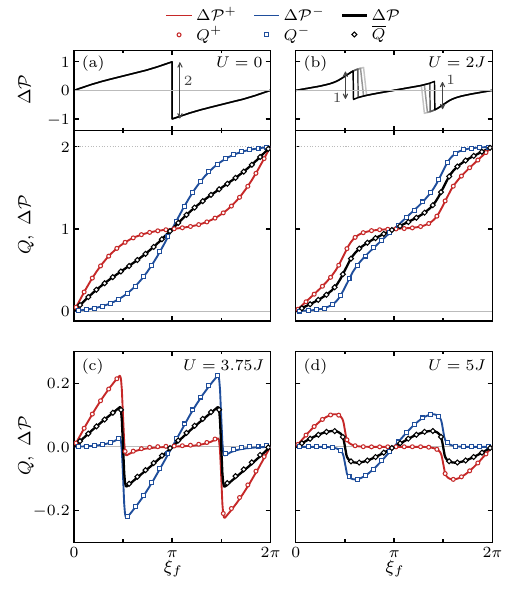}
    \caption{Partial-cycle St\v{r}eda responses [Eq.~\eqref{def_partial_cycle}] and polarization changes [Eqs.~\eqref{eq:deltaP_minus},~\eqref{eq:deltaP_plus}, and ~\eqref{eq:averageDP}] for (a) $U=0$, (b) $U=2J<U_c$, (c) $U=3.75J$ ($U_c < U<U_s$), and (d) $U=5J>U_s$. Other parameters as in Fig.~\ref{RM_benchmark}.
    Symbols: partial-cycle responses  $Q^\pm(R_{\rm bulk},\xi_f)$ of the central cell of an open chain with $N=96$ sites, for the two unit-cell partitions of Fig.~\ref{scheme_partitions}, and their average $\overline{Q}(R_{\rm bulk},\xi_f)$.
    Solid lines: the corresponding open-chain polarization changes.
    Top strips in (a) and (b): $\Delta \mathcal{P}(\xi_f)$ including the integer jumps produced by electron transfers between the two ends of the chain, for $N=32$, $48$, $64$, and $96$ (light to dark).
    Results for $U=0$ are exact; for $U>0$ they were obtained with DMRG.}
\label{fig_cell_resolved_polarizations}
\end{figure}

Figure~\ref{fig_cell_resolved_polarizations} compares the partial-cycle St\v{r}eda responses and the corresponding polarization changes for four interaction strengths $U$ with the remaining Hamiltonian parameters as in Fig.~\ref{RM_benchmark}. We first consider the BI regime, shown in
Figs.~\ref{fig_cell_resolved_polarizations} $\mathrm{(a)}$ and $\mathrm{(b)}$, for $U=0$ and $U=2\,J$, respectively. The symbols represent the two partition-dependent responses, $Q^{\pm}(R_{\mathrm{bulk}},\xi_f)$ and their average $\overline{Q}(R_{\mathrm{bulk}},\xi_f)$, while the solid curves show the corresponding smooth part of the cut-resolved polarization changes $\Delta \mathcal{P}^{\pm}(\xi_f)$ [Eqs.~\eqref{eq:deltaP_minus} and~\eqref{eq:deltaP_plus}] and their average $\Delta \mathcal{P}^{}(\xi_f)$   [Eq.~\eqref{eq:averageDP}]. For each partition, the partial-cycle St\v{r}eda response closely follows the smooth part of the corresponding polarization change, while their averages reproduce the partition-independent polarization evolution. The top strips in panels $\mathrm{(a)}$ and $\mathrm{(b)}$ show the full averaged polarization change [Eq.~\eqref{eq:averageDP}], including the discontinuities associated with charge transfers between the two ends of the chain, for several system sizes. In the noninteracting case, the polarization exhibits a single jump of approximately two units. At $U=2\,J$, interactions split this discontinuity into two distinct jumps, each carrying approximately a unit of charge. The net contribution of the jumps converges towards the many-body Chern number $C=2$, in accordance with the bulk-boundary correspondence~\cite{Hatsugai2016,Kuno2020,Nakagawa2018}. 

Figures~\ref{fig_cell_resolved_polarizations} $\mathrm{(c)}$ and $\mathrm{(d)}$ show the same comparison but for $U=3.75\,J$ in the BOI regime and $U=5\,J$ in the Mott regime, respectively. The agreement between the partial-cycle St\v{r}eda responses and the cut-based polarization changes persists in both cases, demonstrating that the local bulk St\v{r}eda susceptibility captures the bond-resolved polarization evolution also beyond the nontrivial topological pumping regime.

These results establish the local cell-resolved St\v{r}eda response as a direct probe of the bulk polarization evolution, whose full-cycle integral yields the pumped charge, even in the presence of interactions. We now turn to a microscopic evaluation of this response in the bulk, treating the spatial modulation as a slowly varying perturbation of the crystalline system.

\section{Wigner-Moyal gradient expansion}\label{SecIV}
The local St\v{r}eda response can be formulated in terms of single-particle Green's functions using a Wigner-Moyal gradient expansion~\cite{Rammer1986,Rammer2007}.
We consider a one-dimensional lattice with unit-cell length $L_s$ and $d_s$ internal degrees of freedom per cell, labeled by the index $R$, and work with a fixed unit-cell partition. All two-point single-particle quantities, i.e., the single-particle Hamiltonian $h$, the self-energy $\Sigma(z)$, and the Green's function $\mathrm{G}(z)$, are written as $d_s \times d_s$ matrices $\bm{\mathrm{O}}_{RR'}$ in the internal space (see Appendix~\ref{app_Wigner} for details). 

We also introduce the center and relative cell coordinates
\begin{equation}
X=\frac{R+R'}{2},
\qquad
r=R-R'.
\end{equation}
 For a crystalline lattice, all these  quantities depend only on the relative cell coordinate, namely, $\bm{\mathrm{O}}_{RR'}=\bm{\mathrm{O}}_{r}$.
 The spatial deformation in Eq.~\eqref{bond-twist} breaks the original lattice translational symmetry by making the noninteracting part of the Hamiltonian depend on the center coordinate. In particular,
\begin{equation}
[\bm h_{R-R'}]^{\nu\nu'}(\xi)
\rightarrow
[\bm h_{R-R'}]^{\nu\nu'}
\left(\xi-\alpha L_s X -\alpha\frac{\delta_\nu+\delta_{\nu'}}{2}\right),
\label{h_rel_CM}
\end{equation}
where $\delta_{\nu}$ is the position of orbital $\nu$ within the cell.
Thus, the dependence on the relative coordinate $r$ retains the microscopic structure of the original lattice, while the center coordinate $X$ describes the slow spatial variation induced by the $\alpha$-probe. This separation of scales can be made explicit by introducing the Wigner transform,
\begin{equation}
\widetilde{\bm{\mathrm O}}(k,X)\equiv\sum_r e^{-ikr} \bm{\mathrm O}_{X+r/2,X-r/2}.
\label{Wigner_transform}
\end{equation}
Here, $k$ is the quasimomentum conjugate to the relative cell coordinate $r$. At $\alpha=0$, lattice translation invariance is restored, and the Wigner transform becomes independent of $X$, reducing to the usual Bloch representation,
\begin{equation}
\widetilde{\bm{\mathrm O}}(k,X)\Bigg\rvert_{\alpha=0}
= \sum_r e^{-ikr}\bm{\mathrm O}_{r}
\equiv \bm{\mathrm O}(k).
\label{Bloch_rep}
\end{equation}

Using the Wigner transform in Eq.~\eqref{Wigner_transform}, matrix products in real space become Moyal products~\cite{Rammer1986,Rammer2007}, so that the Dyson equation reads
\begin{equation}
    \Big[z \bm{\mathrm{I}}-\widetilde{\bm{h}}(k,X)-\widetilde{\bm{\Sigma}}(k,X)\Big]\,\star\,\widetilde{\bm{\mathrm G}}(k,X) =  \bm{\mathrm{I}},
    \label{Dyson_Wigner}
\end{equation}
with the star (or Moyal) product defined as
\begin{equation}
    \star = e^{\frac{i}{2} \left(\overleftarrow{\partial}_X \overrightarrow{\partial}_k-\overleftarrow{\partial}_k \overrightarrow{\partial}_X\right)}.
\end{equation}

For $\alpha L_s\ll1$, the $X$-dependence varies slowly on the scale of the unit cell, allowing Eq.~\eqref{Dyson_Wigner} to be expanded systematically in gradients.  We express the Green's function and self-energy order by order in gradients as
 \begin{equation}
 \widetilde{\bm{\mathrm G}} =  \widetilde{\bm{\mathrm G}}^{(0)}  +  \widetilde{\bm{\mathrm G}}^{(1)} + \dots,\qquad   \widetilde{\bm{\Sigma}}=\widetilde{\bm\Sigma}^{(0)}  +  \widetilde{\bm\Sigma}^{(1)} + \dots,
 \label{Wigner_expansion}
 \end{equation}
 where the superscript denotes the order in the gradient expansion and the arguments $(k,X,\xi,z)$ are suppressed for the sake of brevity. Substituting Eq.~\eqref{Wigner_expansion} into Eq.~\eqref{Dyson_Wigner}, we find
 \begin{eqnarray}
\label{G0}
    \widetilde{\bm{\mathrm G}}^{(0)}\!&=&\! \left(z\bm{\mathrm{I}} - \widetilde{\bm h}-\widetilde{\bm\Sigma}^{(0)}\right)^{-1},\\
    \notag
    \widetilde{\bm{\mathrm G}}^{(1)}\!&=&\!-\frac{i}{2}\widetilde{\bm{\mathrm G}}^{(0)}\left(\frac{\partial\left(\widetilde{\bm{\mathrm G}}^{(0)}\right)^{-1}}{\partial X}\frac {\partial\widetilde{\bm{\mathrm G}}^{(0)}}{\partial k} -\frac{\partial\left(\widetilde{\bm{\mathrm G}}^{(0)}\right)^{-1}}{\partial k}\frac {\partial\widetilde{\bm{\mathrm G}}^{(0)}}{\partial X}\right)\\
    & &+ \widetilde{\bm{\mathrm G}}^{(0)}\widetilde{\bm\Sigma
    }^{(1)}\widetilde{\bm{\mathrm G}}^{(0)}.
    \label{G1}
\end{eqnarray}
 
 At zeroth order, gradients of the center coordinate are neglected, so the system is treated locally as a translationally invariant system with the parameters fixed at their value at $X$. The corresponding Wigner-transformed Green's function is given by the ``frozen" propagator $\widetilde{\bm{\mathrm{G}}}^{(0)}$. The next-order correction arises from the Moyal product and the corresponding first-order correction to the self-energy, $\widetilde{\bm\Sigma}^{(1)}$.

Since the slow dependence enters through $\xi-\alpha L_sX$, one has
\begin{equation}
    \partial_X = -L_s\alpha\partial_{\xi}\,,
    \label{deriv}
\end{equation}
in Eq.~\eqref{G1}, so that the first-order gradient expansion is also sufficient to obtain the Wigner transformed propagator to linear order in the $\alpha$-probe.  In order to use the first-order expansion in $\alpha$, we consider that $ L_s \alpha |R| \ll 1$, or equivalently, cells with $|R| \ll R_{\textrm{max}}\sim 1/(L_s\alpha)$.
 
Writing the cell-averaged density in terms of the Wigner-transformed propagator, and inserting Eqs.~\eqref{G0} and~\eqref{G1} (see Appendix~\ref{app_Wigner}),  we find for the local St\v{r}eda response
\begin{align}
\notag
     \frac{\partial n^{\mathrm{cell}}(R,\xi)}{\partial \alpha}\Bigg\rvert_{\alpha=0}\!\!\!\!\!\!\!\!\!=& \frac{\partial n^{\mathrm{cell}}_{\mathrm{fr}}}{\partial \alpha}\Bigg\rvert_{\alpha=0}\!\!\!\!\!+ \!\int\!\!\!\!\!\!\int\!\!\frac{d k dz e^{z0^{+}}}{L_s(2\pi)^2 i }\mathrm{tr}\left[ \bm{\mathrm{G}}\frac{\partial\widetilde{\bm\Sigma
    }^{(1)}}{\partial \alpha}\Bigg\rvert_{\alpha=0}\!\!\!\!\!\!\!\bm{\mathrm{G}}\right]\\
    \notag    
    +\!\!\int\!\!\!\!\!\!\int\!\!\frac{dk dz e^{z0^{+}}}{8\pi^2}&\mathrm{tr}\left[\bm{\mathrm{G}}\frac{\partial \bm{\mathrm{G}}^{-1}}{\partial \xi}\frac{\partial\bm{\mathrm{G}}}{\partial k}- \bm{\mathrm{G}}\frac{\partial \bm{\mathrm{G}}^{-1}}{\partial k}\frac{\partial\bm{\mathrm{G}}}{\partial \xi}\right],\\
    \label{streda1D}
\end{align}
where $\bm{\mathrm{G}}\equiv \bm{\mathrm{G}}(k,\xi,z)$ is the Bloch Green's function of the undeformed lattice. Here $\mathrm{tr}[\dots]$ traces over the internal degrees of freedom and the integral runs along a line parallel to the imaginary axis $z= \mu+i\omega'$. The infinitesimal convergence factor $e^{z0^{+}}$ specifies the appropriate prescription for frequency integration.
The first term in Eq.~\eqref{streda1D} is the $\alpha$ variation of the cell-averaged density of a translationally invariant interacting Hamiltonian with parameters frozen at the local value of the modulation, obtained from $\widetilde{\bm{\mathrm{G}}}^{(0)}$ [Eq.~\eqref{frozen_n}]. As follows from Eq.~\eqref{h_rel_CM}, varying $\alpha$ changes the frozen Hamiltonian at a given cell both through a shift of the pump phase, $\xi'=\xi-\alpha L_s R$, and through an $\mathcal{O}(\alpha)$ intracell deformation of the Hamiltonian. Thus, varying $\alpha$ amounts to moving along the original pump cycle while introducing an infinitesimal deformation of the Hamiltonian in parameter space. If the many-body gap remains open throughout the cycle, this infinitesimal deformation cannot change the insulating phase or its filling for sufficiently small $\alpha$. Consequently,
\begin{equation}
\frac{\partial n^{\mathrm{cell}}_{\mathrm{fr}}(R,\xi)}{\partial \alpha}\Bigg\rvert_{\alpha=0}=0\qquad \forall\, \xi\in [0,2\pi).
\label{no_frozen_response}    
\end{equation}
We note that the vanishing of the frozen cell-averaged density response at every point along the insulating cycle implies that $n^{\mathrm{cell}}_{\mathrm{fr}}(R,\xi)=n_0^{\mathrm{cell}}$, with $n_0^{\mathrm{cell}}$ the unperturbed cell-averaged density in Eq.~\eqref{bound_charge_P}. Thus, the excess bound charge in a given cell, relative to the $\alpha=0$ cell density, is entirely accounted for by the first-order Moyal terms in Eq.~\eqref{G1}.

The expression for the local bulk St\v{r}eda response in Eq.~\eqref{streda1D} can be analyzed explicitly in the noninteracting limit, and, in the correlated case, by following the logic of Refs.~\cite{PeraltaGavensky2023,Markov2026} and decomposing the particle density into its two Luttinger constituents (the Luttinger count and the Luttinger integral). In Sec.~\ref{SecIVA} we first show that, without interactions, the St\v{r}eda response reduces to the Berry curvature expression for the change in polarization. In Sec.~\ref{SecIVB}, we turn back to the interacting problem and examine how the two Luttinger constituents contribute to the pumped charge. This allows us to identify which part of the response is captured by the topological invariant constructed from the single-particle Green's function [Eq.~\eqref{N3}], and to isolate the additional contributions to the many-body Chern number.

\subsection{Non-interacting limit}\label{SecIVA}

In the absence of interactions $\bm\Sigma=0$, and 
\begin{equation}
    \bm{\mathrm{G}}(k,\xi,z) = \bm{g}(k,\xi,z) = \big(z\bm{\mathrm{I}}-\bm{h}(k,\xi)\big)^{-1},
\end{equation}
with $\bm{h}(k,\xi)$ the Bloch Hamiltonian obtained by Fourier transforming with respect to the relative cell index [see Eq.~\eqref{Bloch_rep}]. In this case, the cell-resolved St\v{r}eda response can be evaluated analytically by contour integration in the complex plane in Eq.~\eqref{streda1D}. Provided the chemical potential lies in a gap at the chosen $\xi$ (or equivalently, there are no poles of $\bm{\mathrm{G}}(k,\xi)$ at $z=\mu$), we obtain
\begin{equation}
     \left.\frac{\partial n^{\mathrm{cell}}(R,\xi)}{\partial\alpha}\right\rvert_{\alpha=0} = \frac{1}{2\pi}\sum_{\beta\in \textrm{occ}} \int_{0}^{2\pi}dk \,\mathcal{F}^\mathrm{cell}_{\beta}(\xi,k)\,,
        \label{streda_response_NI}
\end{equation}
for all cells $R$ satisfying $L_s \alpha |R| \ll 1$. Here, the sum runs over occupied Bloch bands and 
\begin{equation}
    \mathcal{F}^\mathrm{cell}_{\beta}(\xi,k)=i\left(\langle \partial_{\xi} u_{\beta}^\mathrm{cell}|\partial_{k}u_{\beta}^\mathrm{cell}\rangle-\langle \partial_{k} u_{\beta}^\mathrm{cell}|\partial_{\xi}u_{\beta}^\mathrm{cell}\rangle\right)
    \label{Berrycurvature_cell}
\end{equation}
is the Berry curvature of band $\beta$ in the $(\xi,k)$ parameter space, with $|u_{\beta}^\mathrm{cell}\rangle\equiv |u_{\beta}^\mathrm{cell}(k,\xi)\rangle$ the corresponding eigenstate of $\bm{h}(k,\xi)$. Integrating Eq.~\eqref{streda_response_NI} over a partial pumping cycle gives
\begin{eqnarray}
\notag
Q^{\mathrm{cell}}(R,\xi_f)&=&\int_0^{\xi_f}
d\xi\left.
\frac{\partial n^{\mathrm{cell}}(R,\xi)}{\partial\alpha}\right\rvert_{\alpha=0}\\
\notag
&=&
\frac{1}{2\pi}
\sum_{\beta\in\mathrm{occ}}
\int_0^{\xi_f}d\xi
\int_0^{2\pi}dk\,
\mathcal{F}_{\beta}^\mathrm{cell}(\xi,k)\\
&=& \Delta \mathcal{P}^{\mathrm{cell}}(\xi_f) =\mathcal{P}^{\mathrm{cell}}(\xi_f)-\mathcal{P}^{\mathrm{cell}}(0)  .
\label{streda_response_NI_integrated}
\end{eqnarray}

This is the standard Berry curvature expression for the change in polarization over the same portion of an adiabatic pumping cycle~\cite{Thouless1983,Niu1984,Citro2023,KingSmith1993,Vanderbilt1993,Resta1994,Asboth2016}, providing a microscopic noninteracting validation of Eq.~\eqref{partial_local_Streda}. Importantly, the Berry curvature is defined by the Bloch Hamiltonian associated with the chosen unit-cell convention, since the Bloch momentum $k$ is introduced by Fourier transforming the relative cell index. Changing the unit-cell partition can therefore modify the Berry curvature, and hence its integral over a partial cycle~\cite{Simon2020}, consistently with the corresponding change in the coarse-grained polarization. In a dynamical realization of the pump~\cite{Thouless1983}, with $\xi(t)=2\pi t/T$, this partial-cycle integral corresponds to the time-integrated current up to $t_f= T \xi_f/2\pi$ flowing across the intercell bonds in the chosen unit-cell partition~\cite{Watanabe2018}.  Over a complete cycle ($\xi_f=2\pi$), the integral in Eq.~\eqref{streda_response_NI_integrated} gives the Chern number of the occupied Bloch manifold and is independent of the unit-cell convention.

In Appendix~\ref{App_unitcell_NI} we make this unit-cell dependence explicit for the noninteracting limit of the Rice-Mele-Hubbard model of Sec.~\ref{SecIII}. We show that the difference between the partial-cycle responses associated with the two unit-cell choices in Fig.~\ref{scheme_partitions} is entirely accounted for by the change in the intracell dipole contribution to the polarization. This provides an analytical understanding of the partition dependence observed in Fig.~\ref{fig_cell_resolved_polarizations}$\mathrm{(a)}$. On the other hand, the average in Eq.~\eqref{average_partial_Streda} is independent of the unit-cell convention and coincides with the conventional bulk polarization change defined in Refs.~\cite{KingSmith1993,Resta1998}.
 
\subsection{Decomposition and St\v{r}eda response of the Luttinger constituents}\label{SecIVB}

We now turn back to the interacting case and analyze how the two Luttinger constituents contribute to the total St\v{r}eda response. Following Refs.~\cite{PeraltaGavensky2023,Markov2026}, we decompose the cell-averaged particle density into the Luttinger count and the Luttinger integral~\cite{Luttinger1960,Abrikosov1963}
\begin{equation}
    n^{\mathrm{cell}}(R,\xi) = n_1^{\mathrm{cell}}(R,\xi) + \Delta n_1^{\mathrm{cell}}(R,\xi),
    \label{Luttinger_decomposition}
\end{equation}
where
\begin{eqnarray}
\notag
    n_1^{\mathrm{cell}}(R,\xi)\!\!&=&\!\!-\sum_{R'}\!\!\int\!\!\frac{dz e^{z0^{+}}}{2\pi L_s i}\textrm{tr}[\bm{\mathrm{G}}_{RR'}^{-1}(z,\xi)\partial_z\bm{\mathrm{G}}_{R'R}(z,\xi)]\\
    \notag
    \Delta n_1^{\mathrm{cell}}(R,\xi)\!\!&=&\!\!\sum_{R'}\!\!\int\!\! \frac{dz e^{z0^{+}}}{2\pi L_s i}\!\textrm{tr}[\partial_z\bm{\Sigma}_{RR'}(z,\xi)\bm{\mathrm{G}}_{R'R}(z,\xi)].\\
    \label{Luttinger_constituents}
\end{eqnarray}

The  cycle-integrated St\v{r}eda responses of the two constituents define the Luttinger count and the Luttinger integral contributions to the pumped charge,
\begin{align}
\notag
    Q_1 \equiv &\int_0^{2\pi}\!\!\!d\xi \left.\frac{\partial n_1^{\mathrm{cell}}(R,\xi)}{\partial \alpha}\right|_{\alpha=0},\\
    \Delta Q_1 \equiv &\int_0^{2\pi}\!\!\!d\xi \left.\frac{\partial \Delta n_1^\mathrm{cell}(R,\xi)}{\partial \alpha}\right|_{\alpha=0},
    \label{defs_Q1_deltaQ1}
\end{align}
such that
\begin{equation}
    Q_p = Q_1 + \Delta Q_1.
    \label{pumped_charge_decomposition}
\end{equation}

To evaluate these responses, we express the Luttinger constituents in terms of the Wigner-transformed Green's function and self-energy, so that the matrix products in Eq.~\eqref{Luttinger_constituents} become Moyal products, and expand them to first order in gradients (see Appendix~\ref{app_expansion_Luttinger_terms}). Upon integration over a complete cycle, several of the resulting terms  vanish as a consequence of the periodicity in $k$ and $\xi$. The Luttinger count contribution in Eq.~\eqref{defs_Q1_deltaQ1} is found to be
\begin{equation}
Q_1 = N_3[\bm{\mathrm{G}}] + Q_1^{\mathrm{fr}} + Q_1^{\mathrm{bd}}, 
    \label{Streda_n1}
\end{equation}
where $N_3[\bm{\mathrm{G}}]$ is the three-dimensional winding number of the single-particle Green's function defined in Eq.~\eqref{N3}, and
\begin{align}
\label{Q1_fr}
    Q_1^{\mathrm{fr}} =& \int_0^{2\pi} d\xi \left. \frac{\partial n_{\mathrm{fr},1}^{\mathrm{cell}}(R,\xi)}{\partial\alpha}\right|_{\alpha=0},\\
    \label{Q1_bd}
    Q_1^{\mathrm{bd}}=& \int_0^{2\pi}\!\!\!\!\int\!\!\frac{d\xi dk}{2 L_s\pi^2}\textrm{Im}\,\textrm{tr}\left[\frac{\partial \widetilde{\bm{\Sigma}}^{(1)}(\mu+i0^{+})}{\partial \alpha}\Bigg\rvert_{\alpha=0}\!\!\!\!\!\!\bm{\mathrm{G}}(\mu+i0^{+})\right].
\end{align}
The term $Q_1^{\mathrm{fr}}$ is the cycle-integrated response of the frozen Luttinger count, $n_{\mathrm{fr},1}^{\mathrm{cell}}$, i.e., of the Luttinger count computed with the zeroth order propagator $\widetilde{\bm{\mathrm{G}}}^{(0)}$ [Eq.~\eqref{frozen_Luttinger_count}]. The term $Q_1^{\mathrm{bd}}$ originates from the integral of a total frequency derivative and reduces to a boundary contribution at the chemical potential. The corresponding expression for $\Delta Q_1$ in Eq.~\eqref{defs_Q1_deltaQ1} is given in Eq.~\eqref{streda_Luttinger_integral}.

Combining Eqs.~\eqref{pumped_charge_decomposition} and~\eqref{Streda_n1}, the many-body Chern number, obtained from the bulk St\v{r}eda response following Eqs.~\eqref{local_Streda} and~\eqref{bulk_limit_C}, decomposes as
\begin{equation}
    C = N_3[\bm{\mathrm{G}}] + \Delta N_3,
    \label{CMB_N3+DeltaN3}
\end{equation}
with
\begin{equation}
    \Delta N_3 = \Delta Q_1 + Q_1^{\mathrm{fr}} + Q_1^{\mathrm{bd}}.
    \label{DeltaN3}
\end{equation}

Equation~\eqref{CMB_N3+DeltaN3} provides an exact decomposition of the many-body Chern number $C$ in terms of the Green's function invariant in Eq.~\eqref{N3} and the additional contributions identified in Eq.~\eqref{DeltaN3}, in the same spirit as Ref.~\cite{PeraltaGavensky2023}. Importantly, it does not rely on perturbative assumptions in the interaction strength. Each of the three corrections in Eq.~\eqref{DeltaN3} vanishes under a distinct condition. First, if the frozen Green's function $\widetilde{\bm{\mathrm{G}}}^{(0)}$ has neither poles nor zeros at the chemical potential throughout the pumping cycle, the frozen Luttinger count cannot change under the infinitesimal deformation $\alpha$, and $\mathrm{Q}_1^{\mathrm{fr}}=0$. Second, in this case the Green's function is also regular at $\mu$, and $Q_1^{\mathrm{bd}}=0$ provided the first-order self-energy correction $\partial_{\alpha}\widetilde{\bm{\Sigma}}^{(1)}$ is regular there as well. Under these two conditions, the cycle-integrated St\v{r}eda response of the bulk Luttinger count is given by the Green's function invariant, $Q_1 = N_3[\bm{\mathrm{G}}]$. Finally, $C=N_3[\bm{\mathrm{G}}]$ further requires the St\v{r}eda response of the Luttinger integral to vanish, $\Delta Q_1=0$.

This result clarifies the limitations of the single-particle Green's function expression for changes in many-body polarization derived in Ref.~\cite{Nourafkan2013}. Applied to a full Thouless cycle, the expression of Ref.~\cite{Nourafkan2013} identifies the pumped charge with $N_3[\bm{\mathrm{G}}]$. Our decomposition shows that this identification does not hold in general, since the many-body Chern number may contain the additional contributions in Eq.~\eqref{DeltaN3}. In the next section, we explicitly analyze such contributions in the Rice-Mele-Hubbard model studied in Sec.~\ref{SecIII}.

In this model, for sufficiently strong interaction $U$, the many-body gap closes in the thermodynamic limit at isolated points in the pumping cycle ($\xi=\pi/2$ and $3\pi/2$) where the dimerization vanishes. While the single-particle gap remains finite, the self-energy may present a singular response to the spatial deformation at these points as $\alpha\to 0$. As discussed in Appendix~\ref{ap:alpha}, a finite $\alpha$ provides an infrared cutoff by confining the critical region to a characteristic length $L_\alpha$. This motivates taking the $N\to \infty$ and the $\alpha\to 0$ limits together while keeping $0<\alpha N<\pi$ fixed. In the Mott regime, $L_\alpha \propto \alpha^{-2/5}$, so that $L_\alpha/N\propto N^{-3/5}\to 0 $ as $N\to \infty$, and we expect the gradient expansion to remain applicable to the cycle-integrated response.

\section{Green's function topology in the Rice-Mele-Hubbard pump}\label{SecV}

In this section, we investigate the additional contribution $\Delta N_3$ identified in Sec.~\ref{SecIVB} and its role in the relation between the Green's function invariant $N_3[\bm{\mathrm{G}}]$ and the many-body Chern number $C$. In Sec.~\ref{SecVA} we first recall the bulk-boundary relation between the Luttinger count and the Green's function invariant, which connects $N_3[\bm{\mathrm{G}}]$ to the spectral flow of Green's function poles and zeros at a boundary. In Sec.~\ref{SecVB} we analyze the single-particle spectral properties of the Rice-Mele-Hubbard model in finite open chains, examining how Green's function poles and zeros contribute to the two Luttinger constituents in the different interaction regimes, and use the boundary spectral flow to predict $N_3[\bm{\mathrm{G}}]$. Finally, in Sec.~\ref{SecVC} we test these predictions numerically, first by evaluating the bulk St\v{r}eda response of the Luttinger count and Luttinger integral, $Q_1$ and $\Delta Q_1$, in an open chain and then by computing  $N_3[\bm{\mathrm{G}}]$ and the many-body Chern number $C$ in a periodic ring geometry, which provides an independent comparison of the two topological invariants.

\begin{figure*}[t!]
    \centering
    \includegraphics[width=\textwidth]{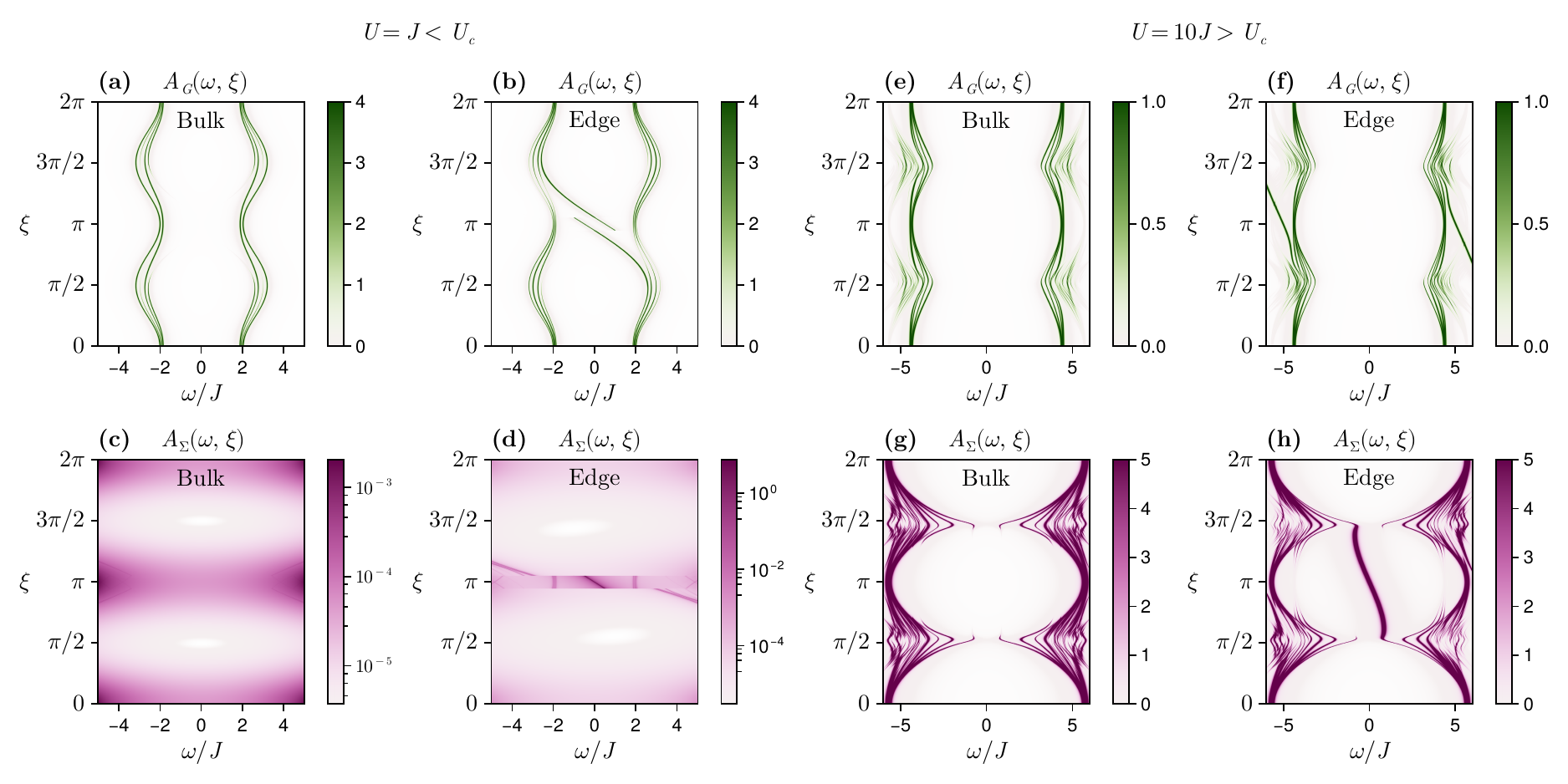}
    \caption{Cell-resolved spectral functions of the Green's function, $A_{\mathrm{G}}$, and self-energy, $A_{\Sigma}$, as functions of frequency $\omega$ and pumping coordinate $\xi$. All spectra are obtained using ED for an open chain of $N=8$ sites at half-filling and averaged over a unit cell located either in the bulk or at the left edge, as indicated. We use $\delta_p=0.9\,J$, with $\Delta_p=3\,J$ for $U<U_c$ and $\Delta_p=J$ for $U>U_c$. The frequencies are measured with respect to the chemical potential, which is set to $\mu=U/2$, corresponding to half-filling. 
   Panels $\mathrm{(a)-(d)}$ show the weakly interacting regime ($U<U_c$) with $A_{\mathrm{G}}$ in the bulk and at the edge in $\mathrm{(a)}$ and $\mathrm{(b)}$, respectively, and $A_{\Sigma}$ in the corresponding regions in $\mathrm{(c)}$ and $\mathrm{(d)}$. The right panels $\mathrm{(e)-(h)}$ show the corresponding quantities in the strongly interacting regime ($U\gg U_c$), following the same panel arrangement. All spectral functions are shown in arbitrary units.}
    \label{fig_spectral_functions}
\end{figure*}


\begin{figure*}[t!]
    \centering
    \includegraphics[width=\textwidth]{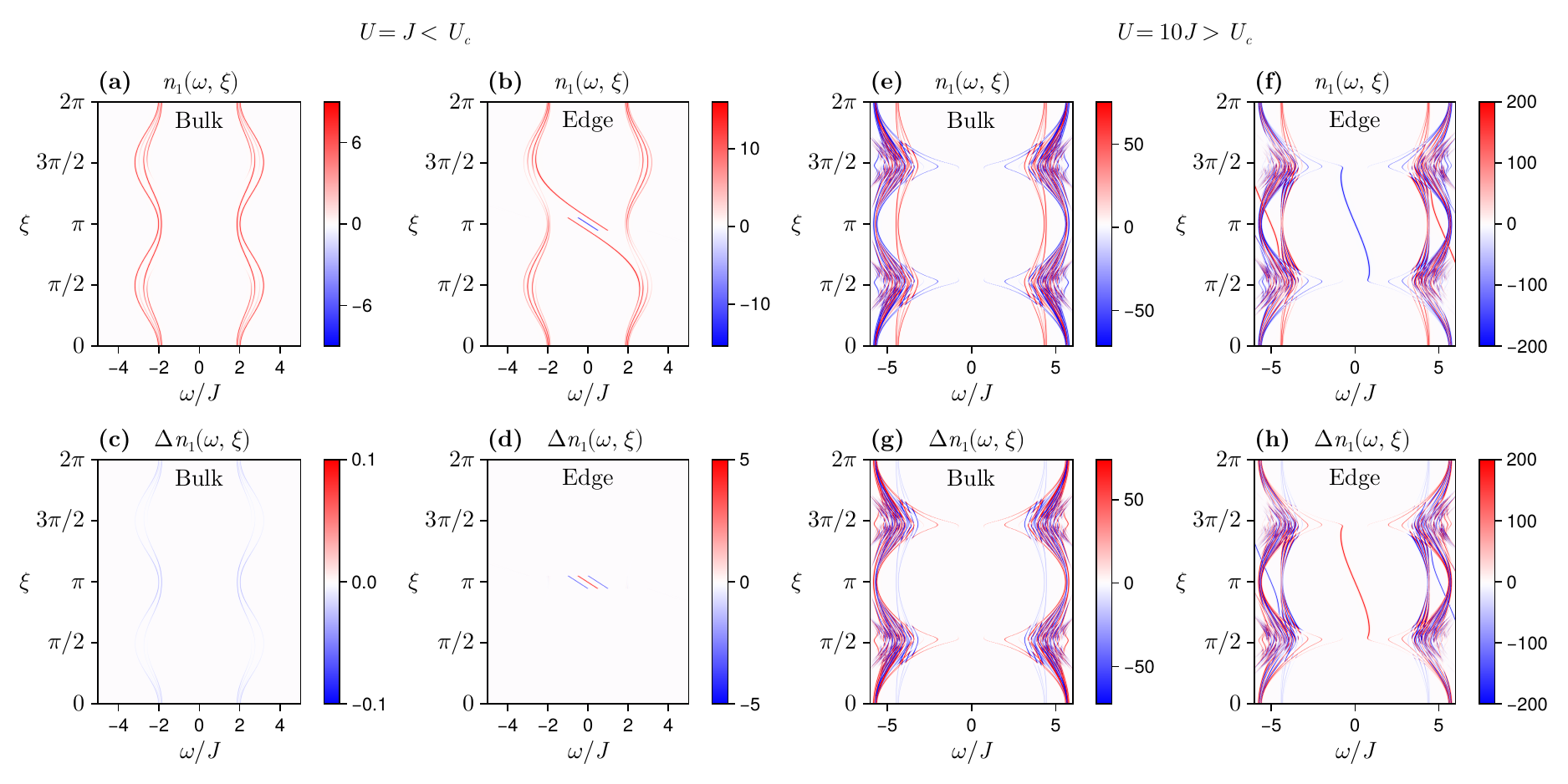}
    \caption{Frequency-resolved kernels of the cell-resolved Luttinger count and integral [see Eq.~\eqref{luttinger_kernels_frequency}] as functions of frequency $\omega$ and pumping coordinate $\xi$. Panels $\mathrm{(a)-(d)}$ show the results for $U<U_c$, in the band insulator regime, while panels $\mathrm{(e)-(h)}$ correspond to $U\gg U_c$, deep in the Mott regime. In each group, the first two panels show the Luttinger count kernels in the bulk and at the left edge, and the last two show the corresponding Luttinger integral kernels. Results are obtained using ED for an open chain of $N=8$ sites at half-filling, with the same parameters as in Fig.~\ref{fig_spectral_functions}.}
    \label{fig_luttinger_constituents}
\end{figure*}

\subsection{Luttinger count and spectral flow interpretation of $N_3[\mathrm{G}]$}\label{SecVA}

We begin by recalling the relation between the global Luttinger count, the generalized Luttinger theorem, and the spectral flow of Green's function poles and zeros. As introduced in Sec.~\ref{SecIVB}, the cell-averaged particle density can be decomposed into the Luttinger count and the Luttinger integral (see Eq.~\eqref{Luttinger_decomposition}). Summing these local contributions over the unit cells, we define the corresponding global quantities as
\begin{align}
    N_1[\mathrm{G}] =& L_s \sum_{R} n_1^{\mathrm{cell}}(R,\xi)\\
    \Delta N_1 =& L_s\sum_R \Delta n_1^{\mathrm{cell}}(R,\xi),
    \notag
\end{align}
so that the total particle number reads
\begin{equation}
    N_p = N_1[\mathrm{G}]+\Delta N_1.
    \label{particle_number_total}
\end{equation}
The global Luttinger count can be equivalently expressed in terms of the full Matsubara Green's function as
\begin{equation}
    N_1[\mathrm{G}] = -\frac{1}{2\pi i}\int dz e^{z0^{+}}\mathrm{Tr}\left[ \mathrm{G}^{-1} \partial_z\mathrm{G} \right] ,
    \label{Luttinger_count_global}
\end{equation}
where $\Tr$ denotes the trace over all spatial and internal degrees of freedom and the frequency integration is performed along a line parallel to the imaginary axis, $z=\mu+i\omega'$. Luttinger's theorem states that the particle number is entirely determined by the Luttinger count, $N_p = N_1[\mathrm{G}]$, a relation established for conventional Fermi liquids~\cite{Luttinger1960,Abrikosov1963,Oshikawa2000}. Its applicability beyond conventional metallic states, including non-Fermi liquids and Mott insulators, has also been investigated~\cite{Georges2001,Essler2002,Dzyaloshinskii2003,Rosch2007,Dave2013,Seki2017,Skolimowski2022,Africani2026}. In these cases, the validity of the generalized Luttinger theorem is not guaranteed, although particle-hole symmetry provides a sufficient condition for it to hold~\cite{Seki2017}.

Using that the integrand in Eq.~\eqref{Luttinger_count_global} is a total frequency derivative, $\mathrm{Tr}[\mathrm{G}^{-1} \partial_z\mathrm{G} ] = \partial_z \mathrm{ln}[\mathrm{det}\,\mathrm{G}]$, and performing the integration in the complex plane, we can express the Luttinger count as the difference between the numbers of poles and zeros below the chemical potential~\cite{Gurarie2011,Seki2017}:
\begin{equation}
    N_1[\mathrm{G}] = \sum_n \Theta(\mu - \varepsilon_n) - \sum_n \Theta(\mu - \chi_n),
    \label{Luttinger_count_poles_zeros}
\end{equation}
where $\varepsilon_n$ and $\chi_n$ are the energies of the Green's function poles and zeros, respectively, counted with their multiplicities, and $\Theta$ is the Heaviside step function. Consequently, its value remains invariant under continuous variations of the system parameters as long as no pole or zero crosses the chemical potential. This pole-minus-zero counting provides a direct spectral representation of the Luttinger count.

We now use this representation to relate the Luttinger count to the Green's function invariant $N_3[\bm{\mathrm{G}}]$. Let us consider a half-infinite chain extending in the positive $x$-direction, so that the system has a single boundary,
and interpret the pumping coordinate $\xi$ as a quasimomentum in an additional synthetic dimension. Provided that the bulk Green's function has neither poles nor zeros at the chemical potential throughout the pumping cycle, the bulk-boundary correspondence of Refs.~\cite{Volovik2009,Gurarie2011,Essin2011,Manmana2012} links the invariant $N_3[\bm{\mathrm{G}}]$ to the change in the global Luttinger count accumulated over the cycle:

\begin{equation}
    N_3[\bm{\mathrm{G}}] = \int_{0}^{2\pi}d\xi \frac{\partial N_1[\mathrm{G}]}{\partial \xi}\,.
    \label{N3_bulk_boundary}
\end{equation}
While $N_1[\mathrm{G}]$ is not finite for a half-infinite system, its changes between different values of $\xi$ are. By assumption, the bulk contribution to the Luttinger count cannot change throughout the cycle. Its net change therefore arises entirely from spectral flow at the edge of the system. Differentiating Eq.~\eqref{Luttinger_count_poles_zeros} with respect to $\xi$ gives
\begin{equation}
    \frac{\partial N_1[\mathrm{G}]}{\partial \xi} = -\sum_n \frac{\partial \varepsilon_n}{\partial \xi}\delta(\mu-\varepsilon_n) + \sum_n \frac{\partial \chi_n}{\partial \xi}\delta(\mu-\chi_n),
    \label{dN1_dxi}
\end{equation}
where the delta functions restrict the contribution to the values of the pumping coordinate at which a boundary pole or zero crosses the chemical potential. Inserting Eq.~\eqref{dN1_dxi} into Eq.~\eqref{N3_bulk_boundary}, we identify $N_3[\bm{\mathrm{G}}]$ with the net signed number of boundary pole crossings minus the corresponding contribution from edge zeros.

For a finite open chain, both boundaries must be taken into account. Their contributions to the spectral flow have opposite signs, reflecting their opposite orientations~\cite{Gurarie2011}, and cancel in the total change of the global Luttinger count over a complete $\xi$-cycle. Nevertheless, when the localization length of the boundary states is small compared to the system size~\cite{Manmana2012}, the spectral flow at each edge can be resolved separately. In this limit, the half-infinite relation in Eq.~\eqref{N3_bulk_boundary} allows us to extract the bulk invariant from the signed spectral flow at a single boundary.  In the following subsection, we apply this method to the Rice-Mele-Hubbard model.

\subsection{Spectral functions and Luttinger constituents in the Rice-Mele-Hubbard model}\label{SecVB}

We now examine the spectral flow of Green's function poles and zeros in the Rice-Mele-Hubbard pump and their relation to the two Luttinger constituents. Throughout this section, frequencies are measured relative to the chemical potential, so that $\omega=0$ corresponds to $z=\mu$. We numerically evaluate the cell-resolved spectral densities of the retarded Green's function and self-energy as
\begin{equation}
\begin{split}
    A_{\mathrm{G}}(R;\; \omega,\; \xi) &= -\frac{1}{\pi}\mathrm{Im}\,\mathrm{tr}[\bm{\mathrm{G}}_{RR}(\omega+\mu+i0^{+},\;\xi)] \\
    A_{\Sigma}(R;\; \omega,\; \xi) &= -\frac{1}{\pi}\mathrm{Im}\,\mathrm{tr}[\bm{\Sigma}_{RR}(\omega+\mu+i0^{+},\;\xi)].
\end{split}
\label{eq_spectral}
\end{equation}
 These quantities provide complementary information about the analytical structure of the Green's function: peaks of $A_{\mathrm{G}}$ identify its poles, whereas peaks in $A_{\mathrm{\Sigma}}$ signal poles of the self-energy, associated with zeros of the determinant of the Green's function. To examine how the two Luttinger constituents are distributed over frequency, we introduce their real-frequency kernels, obtained by analytically continuing the Green's function and self-energy to $z = \mu+ \omega + i0^{+}$ and evaluating
\begin{equation}
\begin{split}
    n_1^{\mathrm{cell}}(R; \;\omega, \xi) = \frac{1}{\pi} \mathrm{Im}&\sum_{R'} \mathrm{tr}\left[ \bm{\mathrm{G}}_{RR'}^{-1}\partial_\omega \bm{\mathrm{G}}_{R'R} \right] \\
    \Delta n_1^{\mathrm{cell}}(R; \;\omega, \xi) = -\frac{1}{\pi} \mathrm{Im}&\sum_{R'} \mathrm{tr}\left[ \partial_\omega \bm{\Sigma}_{RR'} \bm{\mathrm{G}}_{R'R}\right],
    \label{luttinger_kernels_frequency}
\end{split}
\end{equation}
where the arguments $(\mu+\omega + i0^{+},\xi)$ are left implicit. We note that the Green's function spectral density can be expressed as
\begin{equation}
    A_{\mathrm{G}}(R;\; \omega,\; \xi) =  n_1^{\mathrm{cell}}(R; \;\omega, \xi)+ \Delta n_1^{\mathrm{cell}}(R; \;\omega, \xi).
\label{AG_decomposition}
\end{equation}
Integrating these kernels over the occupied part of the real-frequency spectrum recovers the cell-resolved Luttinger count and integral defined in Eq.~\eqref{Luttinger_constituents},
\begin{align}
\notag
    n_1^{\mathrm{cell}}(R,\xi) =& \frac{1}{L_s}\int_{-\infty}^{0} d\omega\, n_1^{\mathrm{cell}}(R; \;\omega, \xi)\\
    \Delta n_1^{\mathrm{cell}}(R,\xi) =& \frac{1}{L_s}\int_{-\infty}^{0} d\omega\,\Delta n_1^{\mathrm{cell}}(R; \;\omega, \xi).
\end{align}

The frequency-resolved kernels allow us to identify how the poles and zeros contribute to the Luttinger count and how the Luttinger integral modifies the single-particle spectral function and the particle density. The spectral functions $A_{\mathrm{G}}$ and $A_{\Sigma}$ [Eq.~\eqref{eq_spectral}] are presented in Fig.~\ref{fig_spectral_functions}, while the corresponding frequency-resolved Luttinger kernels are presented in Fig.~\ref{fig_luttinger_constituents}.  All results are obtained using exact diagonalization (ED) for an open chain of $N=8$ sites at half-filling.

For the open chain, we use exact diagonalization to evaluate the zero-temperature Green's function in its Lehmann representation~\cite{koch20118},
\begin{equation}
    \begin{split}
    G_{i, j; \sigma}(z, \xi) =\sum_m\frac{\langle \Psi_0| \hat{c}_{i, \sigma} | m^{N_p+1}\rangle \langle m^{N_p+1}| \hat{c}^\dagger_{j, \sigma} | \Psi_0\rangle }{z  - (E^{N_p+1}_m - E_0) }\\+ \sum_m\frac{\langle \Psi_0| \hat{c}^\dagger_{j, \sigma} | m^{N_p-1}\rangle \langle m^{N_p-1}| \hat{c}_{i, \sigma} | \Psi_0\rangle }{z  + (E^{N_p-1}_m - E_0)},
    \end{split}
\end{equation}
Here $|\Psi_0\rangle$ and $E_0$ denote the ground state and ground-energy in the half-filled sector, with $N_p=N$. The states $|m^{N_p\pm1}\rangle$ and energies $E^{N_p\pm1}_m$ are the eigenstates and eigenvalues, respectively, of the Hamiltonian in Eq.~(\ref{H_rice-mele_U}) in the sectors with $N_p\pm1$ particles at fixed $\xi$.

We first consider the weakly interacting regime $U = J < U_c$, illustrated in Fig.~\ref{fig_spectral_functions}$\mathrm{(a)-(d)}$ and Fig.~\ref{fig_luttinger_constituents}$\mathrm{(a)-(d)}$. Since the bulk spectral functions [Figs.~\ref{fig_spectral_functions}$\mathrm{(a)}$ and $\mathrm{(c)}$] remain gapped at the chemical potential throughout the pumping cycle, the invariant $N_3[\bm{\mathrm{G}}]$ can be extracted from the spectral flow at a single boundary, following Eqs.~\eqref{N3_bulk_boundary} and~\eqref{dN1_dxi}. In the noninteracting limit, a single spin-degenerate edge mode traverses the bulk gap and merges into the bulk bands during the cycle~\cite{Vanderbilt1993,Asboth2016}. Upon including interactions, this mode splits into two edge-localized branches [Fig.~\ref{fig_spectral_functions}$\mathrm{(b)}$], each carrying half the spectral weight of the original mode, in agreement with Ref.~\cite{Lin2020}. Their successive crossings of the chemical potential are associated with the two distinct jumps in the open-chain polarization observed in Fig.~\ref{fig_cell_resolved_polarizations}$\mathrm{(b)}$. The self-energy spectral function reveals an additional edge-localized feature associated with a Green's function zero, appearing between the two pole branches [Fig.~\ref{fig_spectral_functions}$\mathrm{(d)}$]. 

The frequency-resolved Luttinger kernels in Fig.~\ref{fig_luttinger_constituents}$\mathrm{(b)}$ and $\mathrm{(d)}$ reveal how the different Luttinger contributions combine to reproduce the physical spectral weight. Along the pole branches, the Luttinger count and Luttinger integral kernels have opposite signs, and their sum reproduces the finite edge spectral function in Fig.~\ref{fig_spectral_functions}$\mathrm{(b)}$, as follows from Eq.~\eqref{AG_decomposition}. Along the zero branch, the two kernels exactly cancel each other, as required by Eq.~\eqref{AG_decomposition}, since a zero of the Green's function carries no physical spectral weight. The full-cycle change of the Luttinger count then follows from Eq.~\eqref{dN1_dxi}: the two pole crossings and the zero crossing contribute $+2-1=+1$ per spin. This coincides with the physical charge pumped per spin, so the Luttinger integral undergoes no net change over the cycle. Accounting for spin degeneracy, Eq.~\eqref{N3_bulk_boundary} gives $N_3[\bm{\mathrm{G}}] = 2$, in agreement with the many-body Chern number, $N_3[\bm{\mathrm{G}}] = C = 2$.

The situation is markedly different for interaction strengths exceeding the critical value, $U = 10 J > U_c$, shown in Fig.~\ref{fig_spectral_functions}$\mathrm{(e)-(h)}$ and~\ref{fig_luttinger_constituents}$\mathrm{(e)-(h)}$. As in the weakly interacting regime, the bulk remains gapped to both Green's function poles and zeros at the chemical potential throughout the pumping cycle [Fig.~\ref{fig_spectral_functions}$\mathrm{(e)}$,$\mathrm{(g)}$]. At the edge, however, the pole branches that traversed the gap at weak interactions are now pushed away from the chemical potential and no longer cross it during the cycle [Fig.~\ref{fig_spectral_functions} $\mathrm{(f)}$].
Accordingly, no charge transfer from the edge to the bulk can be observed in Fig.~\ref{fig_spectral_functions} $\mathrm{(e)}$ and $\mathrm{(f)}$, consistent with the zero value of the total pumped charge $Q_p = 0$ deep in the Mott regime. By contrast, the self-energy spectral function reveals an edge-localized branch of Green's function zeros connecting the bulk zero bands above and below the chemical potential [Fig.~\ref{fig_spectral_functions} $\mathrm{(h)}$]. According to Eq.~\eqref{dN1_dxi}, its crossing of the chemical potential changes the Luttinger count by $-1$ per spin over the complete cycle, so that Eq.~\eqref{N3_bulk_boundary} yields a nonzero Green's function invariant, $N_3[\bm{\mathrm{G}}] = -2$, after accounting for spin degeneracy. 

The frequency-resolved Luttinger kernels in Figs.~\ref{fig_luttinger_constituents}$\mathrm{(f)}$ and $\mathrm{(h)}$ show that the edge zero contributes with opposite signs to the two Luttinger constituents, so its contributions cancel in the physical spectral function [Eq.~\eqref{AG_decomposition}]. It therefore contributes to the Green's function invariant through the Luttinger count, without transferring any physical charge. The resulting discrepancy between $N_3[\bm{\mathrm{G}}]$ and the many-body Chern number $C$ must be accounted for by the additional contribution $\Delta N_3 = +2$ in Eq.~\eqref{CMB_N3+DeltaN3}.

To validate the conclusions of the spectral flow analysis, in the following subsection we compute $C$ and $N_3[\mathrm{G}]$ independently on a ring and obtain $\Delta N_3$ from their difference.

\subsection{Direct evaluation of bulk topological invariants}\label{SecVC}

\begin{figure}[t!]
    \centering
    \includegraphics[width=0.8\columnwidth]{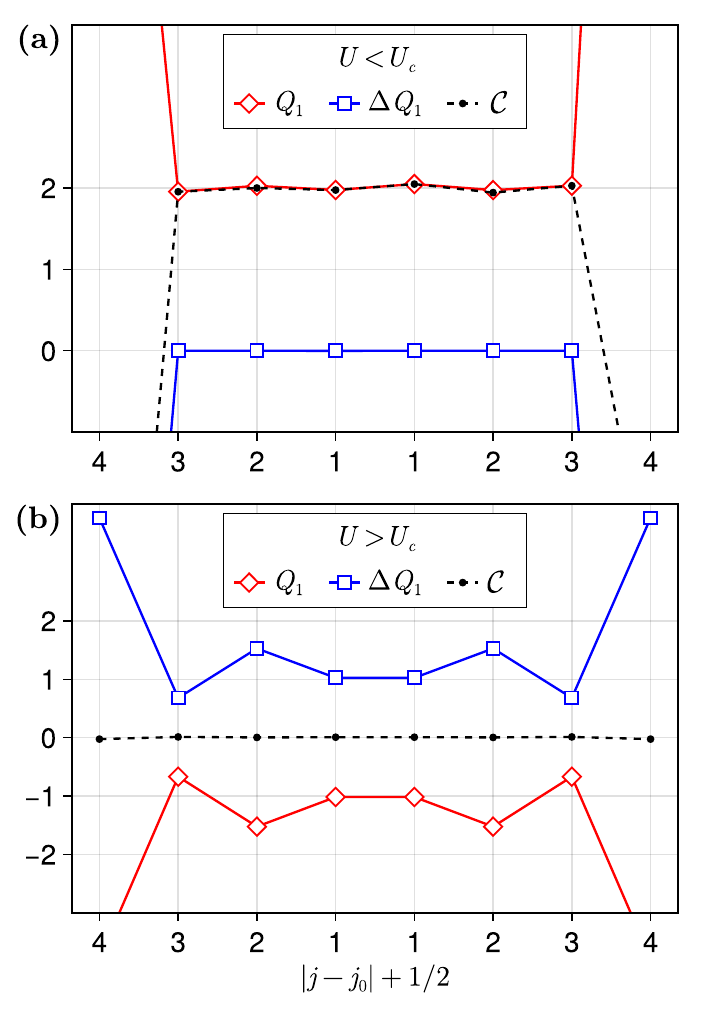}
    \caption{Site-resolved St\v{r}eda responses of the Luttinger count, $Q_1(j)$ (red diamonds) and  of the Luttinger integral, $\Delta Q_1(j)$ (blue squares), together with the site-resolved St\v{r}eda marker, $\mathcal{C}(j)= Q_1(j)+\Delta Q_1(j)$ (black dashed line), for an open Rice-Mele-Hubbard chain of $N=8$ sites at half-filling. The pumping loop is centered at the origin of the $(\delta,\Delta)$ plane with  $\mathrm{(a)}$  $U=J<U_c$, $\delta_p=0.9J$ and $\Delta_p=3J$ and $\mathrm{(b)}$ $U=10J>U_c$, $\delta_p=0.5J$ and $\Delta_p=J$. The $\alpha$ derivatives are evaluated as finite differences with $\alpha=0.01$.}
    \label{fig_streda_responses}
\end{figure}

\begin{figure}[t]
    \centering
    \includegraphics[width=\columnwidth]{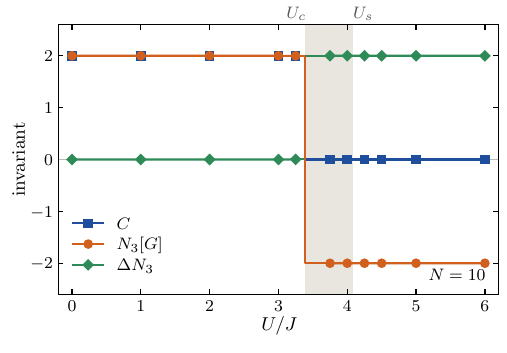}
    \caption{Many-body Chern number, Green's function invariant $N_3[\bm{\mathrm{G}}]$ and $\Delta N_3$ as functions of the interaction $U$ for a Rice-Mele-Hubbard ring with $N=10$ sites at half-filling, with $\delta_p=0.5\,J$ and $\Delta_p=J$. The correction $\Delta N_3$ is not computed independently, but obtained from the difference in Eq.~\eqref{DeltaN3_as_diff}. The gray stripe marks the intermediate BOI phase for $U_c < U < U_s$ ($U_c=3.39J$ and $U_s=4.09J$ for this ring size). The change from $\Delta N_3=0$ to $\Delta N_3 \neq 0$ already occurs at $U\approx U_c$. The symbols show the numerical results. The solid lines guide the eye.}
    \label{figN3vsC_ring}
\end{figure}

The  spectral flow analysis of Sec.~\ref{SecVB} predicts that  the Green's function expression for the many-body polarization of Ref.~\cite{Nourafkan2013} holds in the weakly interacting regime of the Rice-Mele-Hubbard pump and breaks down for $U>U_c$. We test this prediction through two complementary numerical approaches. First, within the framework of Sec.~\ref{SecIVB}, we evaluate the St\v{r}eda responses of the Luttinger count and Luttinger integral, $Q_1$ and $\Delta Q_1$, respectively, for an open chain. As discussed in Sec.~\ref{SecIVB}, if the frozen bulk Green's function has neither poles nor zeros at the chemical potential throughout the pumping cycle, the frozen Luttinger count cannot change under the infinitesimal deformation, so $Q_1^{\mathrm{fr}}=0$. If, in addition, the first-order self-energy correction is regular at $\mu$, the boundary contribution in Eq.~\eqref{DeltaN3} vanishes, $Q_1^{\mathrm{bd}}=0$. Under these conditions, $Q_1 = N_3[\bm{\mathrm{G}}]$ and $\Delta Q_1$ accounts for the correction $\Delta N_3$. The bulk spectral functions in Fig.~\ref{fig_spectral_functions}$\mathrm{(a)},\mathrm{(c)},\mathrm{(e)}$ and $\mathrm{(g)}$ show that the bulk remains gapped to both poles and zeros in the two regimes considered, and the bulk self-energy carries no spectral weight at the chemical potential, so that the bulk St\v{r}eda responses probe the two contributions directly. Second, we evaluate $N_3[\mathrm{G}]$ from its definition in Eq.~\eqref{N3}, using the exact Green's function of a finite ring, and obtain the correction $\Delta N_3$ as its difference from the independently calculated many-body Chern number. The results are presented in Figs.~\ref{fig_streda_responses} and \ref{figN3vsC_ring}.

Figure~\ref{fig_streda_responses} shows the spatial profiles of the St\v{r}eda responses. Here $Q_1(j)$ and $\Delta Q_1(j)$ are the site-resolved counterparts of the responses defined in Sec.~\ref{SecIVB}, obtained by evaluating the Luttinger constituents of Eq.~\eqref{Luttinger_constituents} on site $j$ rather than averaging them over a unit cell. They therefore add up to the site-resolved St\v{r}eda marker $\mathcal{C}(j)=Q_1(j)+\Delta Q_1(j)$. The Luttinger count and integral are evaluated by integrating along a closed contour in the complex $z$ plane enclosing all poles and zeros below the chemical potential.
In the weakly interacting case $U = J < U_c$ [Fig.~\ref{fig_streda_responses}$\mathrm{(a)}$], both $Q_1(j)$ and $\mathcal{C}(j)$ develop a bulk plateau around the quantized many-body Chern number $C=2$. Remarkably, not only does $Q_1(j)$ correctly reflect the quantized mean value of the St\v{r}eda marker $\mathcal{C}(j)$ deep in the bulk, but it also accounts for the non-quantized weak variations of the marker distribution. Accordingly, the values of $\Delta Q_1(j)$ vanish in the bulk, showing that the Luttinger count response accounts for essentially the entire pumped charge in this regime. 

In contrast, deep in the Mott regime, $U = 10J > U_s$ [Fig.~\ref{fig_streda_responses}$\mathrm{(b)}$], the Luttinger integral response $\Delta Q_1(j)$ acquires a nonzero value. It compensates the response of the Luttinger count, so that their sum reproduces the vanishing total pumped charge. Thus, the open-chain calculation reveals the emergence of a substantial Luttinger integral contribution to the bulk density response in the strongly correlated regime. However, finite-size effects prevent a reliable determination of $N_3[\bm{\mathrm{G}}]$ from the bulk average of  $Q_1(j)$ alone, since the corresponding profile does not develop a sufficiently well-defined quantized plateau.

To determine the topological invariants independently, we turn to the periodic ring geometry. The Green's function invariant is evaluated  directly from its definition in Eq.~\eqref{N3}. The many-body Chern number is calculated by threading the ring with a magnetic flux $\varphi$, which introduces a twist in the boundary conditions. Denoting the corresponding many-body ground state as $|\Psi_0(\xi,\varphi)\rangle$, we have~\cite{Niu1984}
\begin{equation}
    C = \frac{i}{2\pi}\int_0^{2\pi}d\xi\int_0^{2\pi} d\varphi \left(\langle \partial_{\xi}\Psi_0|\partial_{\varphi}\Psi_0\rangle -\langle \partial_{\varphi}\Psi_0|\partial_{\xi}\Psi_0\rangle\right).
\end{equation}
The additional contribution $\Delta N_3$ is then obtained from the difference
\begin{equation}
    \Delta N_3 = C - N_3[\bm{\mathrm{G}}].
    \label{DeltaN3_as_diff}
\end{equation}

Numerically, we obtain $|\Psi_0(\xi,\varphi)\rangle$ by exact diagonalization on an $N=10$ ring and evaluate $C$ using the lattice method of Fukui, Hatsugai and Suzuki~\cite{fukui2005chern}. The Green's function in Eq.~\eqref{N3} is calculated using the Lanczos continued-fraction method of Gagliano and Balseiro~\cite{Gagliano1987,Gagliano1988,Dagotto1994}.
The frequency integral is performed along $z=\mu+i\omega'$ with $\mu=U/2$ at the center of the charge gap, and we use up to $384$ values of $\xi$. The Chern number $C$ is an integer by construction and $N_3[\bm{\mathrm{G}}]$ differs from an integer by less than $2\times10^{-3}$.

Figure~\ref{figN3vsC_ring} shows the dependence of $N_3[\bm{\mathrm{G}}]$, $\Delta N_3$ and the many-body Chern number $C$ on the Hubbard interaction strength $U$ for a $N=10$-site ring at half-filling. These numerical results clearly confirm the predictions of the edge spectral flow analysis of Sec.~\ref{SecVB}. For $U<U_c$, the Green's function invariant correctly reproduces the many-body Chern number, $N_3[\bm{\mathrm{G}}] = C = 2$, and consequently $\Delta N_3  = 0$.  At stronger interactions, encompassing the bond-ordered and Mott insulating regimes sampled by the pumping loop, the two invariants depart from one another: we find $N_3[\bm{\mathrm{G}}] = -2$ while the many-body Chern number vanishes. The resulting correction is $\Delta N_3 = +2$, precisely compensating the nonzero Green's function invariant.

Summarizing, in this section we investigated the conditions under which $\Delta N_3$  acquires a nonzero value in the Rice-Mele-Hubbard pump. The bulk-boundary correspondence discussed in Sec.~\ref{SecVA}, which relates the Green's function invariant $N_3[\bm{\mathrm{G}}]$ to the change of the global Luttinger count $N_1[\mathrm{G}]$ over the pumping cycle~\cite{Volovik2009,Gurarie2011,Essin2011,Manmana2012}, provides a way to identify when the single-particle Green's function expression of Ref.~\cite{Nourafkan2013} is sufficient to describe the full-cycle change in many-body polarization. The key requirement is that the net spectral flow of poles and zeros, as measured by the change in the Luttinger count, must correctly account for the physical charge transferred at the boundary during the cycle. When this condition is not satisfied, the additional contribution associated with the St\v{r}eda response of the Luttinger integral must be taken into account, reflecting the effect of vertex corrections beyond the single-particle invariant~\cite{Blason2023,Africani2026}.  

\section{Conclusions and outlook}\label{SecVI}

A central lesson of the modern theory of polarization is that the charge density of a periodic crystal does not determine its polarization~\cite{Martin1974,Resta1994}: the dipole of the bulk unit-cell density is ill defined, and its variations along an adiabatic path miss the charge that flows across cell boundaries. For this reason, polarization changes and pumped charges have traditionally been formulated in terms of the integrated adiabatic current~\cite{KingSmith1993,Vanderbilt1993,Resta1994}, and probed through global or dynamical observables. In this work, we have shown that, contrary to this intuition, local bulk densities suffice, provided one asks the right question: not how the density changes along the cycle, but how it responds to a static, spatially varying deformation of the pumping coordinate, a viewpoint pioneered by Niu~\cite{Niu1994}. In close analogy with the St\v{r}eda formula for the Hall conductance~\cite{Streda1982,Widom1982}, this response is an equilibrium observable that remains well defined in correlated phases. Integrated over a complete cycle in a bulk unit cell, it yields the many-body Chern number of interacting Thouless pumps, thereby defining a local topological marker. Its reach, however, is not limited to closed cycles: as long as the many-body gap remains open, its partial-cycle integrals measure the generally non-quantized charge transported across individual bonds. For each unit-cell choice, this static ground-state susceptibility then reproduces the corresponding change in the inequivalent Berry phase polarizations identified in Ref.~\cite{Watanabe2018}. We illustrate these findings through numerical simulations of the paradigmatic Rice-Mele-Hubbard model. By circumventing the need for currents and dynamical protocols, this approach may simplify both the experimental and numerical assessment of many-body polarization and pumped charge. 

Since the density is a single-particle observable, the local St\v{r}eda response can be expressed exactly in terms of the full single-particle Green's function, which we achieved through a Wigner-Moyal expansion. This raises the question of whether the pumped charge is fully captured by single-particle Green's function topology, as suggested by the expression for the many-body polarization proposed in Ref.~\cite{Nourafkan2013}. To address this question, and following the strategy of Ref.~\cite{PeraltaGavensky2023}, we decompose the St\v{r}eda response into contributions from the Luttinger count and the Luttinger integral. This yields an exact decomposition of the many-body Chern number into the Green's function invariant $N_3[\bm{\mathrm{G}}]$ and an additional contribution associated with the Luttinger integral. In the Mott regime of the Rice-Mele-Hubbard pump, a spin-degenerate edge branch of Green's function zeros yields $N_3[\bm{\mathrm{G}}]=-2$ while no charge is pumped, providing an explicit example in which single-particle Green's function expressions fail to describe changes of the many-body polarization.

Several follow-up research directions emerge naturally from our approach. First, the construction applies directly to spin-resolved densities. A spin-resolved St\v{r}eda response would give an equilibrium, real-space probe of adiabatic spin pumping. Second, since the local St\v{r}eda response does not require translational invariance, it is well suited to inhomogeneous, disordered and quasiperiodic pumps~\cite{Hayward2021}. Its static nature makes it a natural target for site-resolved density measurements in the cold-atom platforms where interacting Thouless pumps are now realized~\cite{Walter2023,Viebahn2024}. Third, the boundary zeros identified here connect our results to the broader question of the topological characterization of Mott insulators through Green's function zeros~\cite{Wagner2023,Blason2023}, raising the question of how such zeros may manifest in observable response functions~\cite{Lehmann2025}. Finally, it would be interesting to extend the approach to two-dimensional Thouless pumps with two independent cyclic parameters $\xi_1$ and $\xi_2$, and to assess whether local St\v{r}eda responses can provide access to second Chern numbers $C_2$ and the associated four-dimensional quantum Hall physics~\cite{Kraus2013,Lohse2018,Zilberberg2018}. This would also raise the question of whether an analogous decomposition $C_2=N_5[\bm{\mathrm{G}}]+\Delta N_5$ holds, with $N_5[\bm{\mathrm{G}}]$ a five-dimensional winding number defined over the $(z,k_x,k_y,\xi_1,\xi_2)$ variables.

\paragraph*{Acknowledgments ---} L.P.G. and P.S.C. thank Jorge I. Facio and Armando A. Aligia for insightful discussions. L.P.G. acknowledges support provided by the FRS-FNRS Belgium, the L’Or\'eal-UNESCO for Women in Science Programme and the Simons-Balseiro program. This work was supported by the Consejo Nacional de Investigaciones Científicas y Técnicas (CONICET), Argentina, under PIP Grant No. 11220250100515CO. We acknowledge the Texas Advanced Computing Center (TACC) for providing the computational hardware and the Physics Department at Centro Atómico Bariloche (CNEA) for hosting and operating the HPC cluster used in this work. This work was also supported by the ERC (LATIS
project), the Fondation ULB, and by the French government, managed by the Agence Nationale de la Recherche under the France 2030 programme, reference ANR-23-PETQ-0002.

\paragraph*{Contribution statement ---} L.P.G. conceived and led the project, with input from P.S.C. and A.A.M. during its development. Numerical calculations were performed by P.S.C, A.M.N., and A.A.M. The Wigner-Moyal approach was initiated by P.S.C. and further developed by L.P.G. All authors contributed to discussions and interpretation of the results, as well as to the preparation and revision of the manuscript, and approved its final version.

\paragraph*{AI Use Disclosure ---}
AI-assisted coding tools Claude Code Fable 5.2 (Anthropic) and ChatGPT Astra 6.3 (OpenAI) were used under P.S.C.'s direction to develop numerical codes and plotting scripts. The numerical results were verified through independent implementations (full diagonalization, the QuSpin library~\cite{Weinberg2017,Weinberg2019}) and established benchmarks. The authors take full responsibility for the content of the manuscript.

\appendix
\section{Wigner-Moyal formalism}\label{app_Wigner}

In this appendix, we provide more details on the Wigner-Moyal formalism used in Sec.~\ref{SecIV}.

We consider a one-dimensional lattice with $d_s$ internal degrees of freedom per unit cell. Let $R$ label the unit cells and $\nu=1,\ldots,d_s$ label the orbitals within each cell, whose physical positions are
\begin{equation}
x_{R_\nu}=L_sR+\delta_\nu.
\end{equation}
Here $L_s$ is the unit-cell length and $\delta_\nu$ is the position of orbital $\nu$ within the cell, for a fixed unit cell partition. All two-point single-particle quantities are represented as $d_s\times d_s$ matrices in the internal space,
\begin{equation}
    [\bm{\mathrm{O}}_{RR'}]^{\nu\nu'} = \mathrm{O}_{R_{\nu}R^{\prime}_{\nu'}},
\end{equation}
which applies to the single-particle Hamiltonian $h$, the self-energy $\Sigma(z)$, and the single-particle Green's function $\mathrm{G}(z)$. The Dyson equation then reads 
\begin{equation}
    \sum_{R''}\Big[z \delta_{RR''}\bm{\mathrm{I}}-\bm{h}_{RR''}-\bm{\Sigma}_{RR''}(z)\Big]\bm{\mathrm{G}}_{R''R'}(z) = \delta_{RR'}\bm{\mathrm{I}},
    \label{Dyson_real}
\end{equation}
with $[\bm{\mathrm{I}}]^{\nu\nu'}=\delta_{\nu\nu'}$. Its Wigner transform is the Moyal product form in Eq.~\eqref{Dyson_Wigner}, whose gradient expansion yields Eqs.~\eqref{G0} and~\eqref{G1} of the main text.

Substituting Eq.~\eqref{deriv} in Eq.~\eqref{G1}, we obtain the propagator's first-order response to $\alpha$ 
\begin{eqnarray}
\notag
    \frac{\partial\widetilde{\bm{\mathrm{G}}}}{\partial \alpha}\Bigg\rvert_{\alpha=0}\!\!\!\!\!\!\!\!\!&=& \!\!\frac{\partial  \widetilde{\bm{\mathrm{G}}}^{(0)}}{\partial \alpha}\Bigg\rvert_{\alpha=0}\!\!\!\!\!\!+ \bm{\mathrm{G}}(k)\frac{\partial\widetilde{\bm\Sigma
    }^{(1)}}{\partial \alpha}\Bigg\rvert_{\alpha=0}\!\!\!\!\!\!\!\!\bm{\mathrm{G}}(k)\\
    \notag
    \!\!&+&\!\!\!i\frac{ L_s}{2} \bm{\mathrm{G}}(k)\!\left(\!\frac{\partial\bm{\mathrm{G}}^{-1}(k)}{\partial \xi}\frac{\partial \bm{\mathrm{G}}(k)}{\partial k} - \frac{\partial\bm{\mathrm{G}}^{-1}(k)}{\partial k}\frac{\partial \bm{\mathrm{G}}(k)}{\partial \xi}\!\right),\\
    \label{G_alpha_1}
\end{eqnarray}
where $\bm{\mathrm{G}}\equiv \bm{\mathrm{G}}(k,\xi,z)$ is the Bloch representation of the Green's function in a lattice with crystalline symmetry [see Eq.~\eqref{Bloch_rep}].

The average density in cell $R$, for the chosen unit-cell partition [Eq.~\eqref{averaged_cell_density}], can be written in terms of the Wigner transformed propagator (to all orders in $\alpha$) as
\begin{eqnarray}
   \label{cell_density}
    n^{\mathrm{cell}}(R,\xi) &=& \frac{1}{2\pi L_si}\int dz e^{z0^{+}}\mathrm{tr}[\bm{\mathrm{G}}_{RR}(\xi,z)]\\
    &=&\int\!\!\!\!\!\!\int\!\!\frac{d k dz e^{z0^{+}}}{L_s(2\pi)^2 i } \textrm{tr}[\widetilde{\bm{\mathrm{G}}}(k,X=R,\xi,z)],
    \notag
\end{eqnarray}
where $\mathrm{tr}[\dots]$ traces over the internal degrees of freedom and the integral runs along a line parallel to the imaginary axis $z= \mu+i\omega'$. The infinitesimal convergence factor $e^{z0^{+}}$ specifies the appropriate prescription for frequency integration. Inserting Eq.~\eqref{G_alpha_1} into Eq.~\eqref{cell_density} yields Eq.~\eqref{streda1D} in the main text, where the first term contains the frozen density
\begin{equation}
n^{\mathrm{cell}}_{\mathrm{fr}}(R,\xi) = \int\!\!\!\!\!\!\int\!\!\frac{d k dz }{L_s(2\pi)^2 i }e^{z0^{+}}\textrm{tr}[\widetilde{\bm{\mathrm{G}}}^{(0)}(k,X=R,\xi,z)].
\label{frozen_n}    
\end{equation}

\section{Unit-cell dependence of the partial-cycle St\v{r}eda response in the noninteracting limit}\label{App_unitcell_NI}

In this appendix, we analyze the dependence of the partial-cycle St\v{r}eda response in Eq.~\eqref{streda_response_NI_integrated} on the unit-cell convention more explicitly in the noninteracting limit of the Rice-Mele-Hubbard model studied in Sec.~\ref{SecIII}. As we show below, the difference between the partial-cycle responses associated with the two choices of unit cell in Fig.~\ref{scheme_partitions} is entirely accounted for by the change in the intracell dipole contribution to the polarization. 

To establish this connection, we exploit the fact that the two corresponding Bloch Hamiltonians are related by a momentum-dependent unitary transformation. We denote the two orbital bases by $(A,B)$ in the $+$ convention and $(B,A)$ for the $-$ convention. The Hamiltonians, expressed in their respective bases, read
\begin{align}
\notag
    \bm{h}_{\sigma}^{+}(k,\xi) =& \begin{pmatrix}-\Delta(\xi) & J_{-}(\xi)+J_{+}(\xi)e^{-ik}\\
   J_{-}(\xi)+J_{+}(\xi)e^{ik} & \Delta(\xi)\end{pmatrix}\\
   \bm{h}^{-}_{\sigma}(k,\xi) =& \begin{pmatrix}\Delta(\xi) & J_{+}(\xi)+J_{-}(\xi)e^{-ik}\\
   J_{+}(\xi)+J_{-}(\xi)e^{ik} & -\Delta(\xi)\end{pmatrix}.
\end{align}
Here $\sigma$ labels the spin degree of freedom, while the matrix structure acts on the orbital space. The two Hamiltonians are related by
\begin{align}
\notag
    \bm{h}_{\sigma}^{-}(k,\xi) =& \bm{U}(k)\bm{h}_{\sigma}^{+}(k,\xi)\bm{U}^{\dagger}(k)\\
    \bm{U}(k) = & \begin{pmatrix}
        0 & 1\\
        e^{ik} & 0
    \end{pmatrix}, 
\end{align}
such that $|u_{\beta\sigma}^{-}\rangle = \bm{U}(k)|u_{\beta\sigma}^{+}\rangle$. The corresponding Berry curvatures in Eq.~\eqref{Berrycurvature_cell} are related  by 
\begin{equation}
    \mathcal{F}_{\beta\sigma}^{\,-}(\xi,k)-\mathcal{F}^{\,+}_{\beta\sigma}(\xi,k)=-\frac{1}{2}\partial_{\xi}\langle u^{+}_{\beta\sigma}|\bm{\tau}_z| u_{\beta\sigma}^{+}\rangle, 
\end{equation}
with $\bm{\tau}_z = \mathrm{diag}(1,-1)$ in the $+$ basis. We note their difference is a total derivative with respect to the pumping parameter $\xi$ at fixed quasimomentum $k$. Defining the average partial-cycle polarization change as
\begin{equation}
    \Delta\mathcal{P}(\xi_f) = \frac{\Delta \mathcal{P}^{+}(\xi_f)+\Delta \mathcal{P}^{-}(\xi_f)}{2},
\end{equation}
we can express the two inequivalent bulk St\v{r}eda responses in Eq.~\eqref{streda_response_NI_integrated} as
\begin{align}
\notag
   Q^{+}(R,\xi_f) = \Delta \mathcal{P}^{+}(\xi_f) =& \Delta \mathcal{P}(\xi_f)- \Delta \mathcal{P}_0^{+}(\xi_f)\\   
  Q^{-}(R,\xi_f)=  \Delta \mathcal{P}^{-}(\xi_f) =& \Delta \mathcal{P}(\xi_f)+ \Delta \mathcal{P}_0^{+}(\xi_f),
    \label{seam_polarizations}
\end{align}
with
\begin{align}
\label{intra_cell_diffP}
 \Delta \mathcal{P}_0^{+}(\xi_f) =&   \frac{\Delta \mathcal{P}^{-}(\xi_f)-\Delta\mathcal{P}^{+}(\xi_f)}{2} \\
 \notag
 =& -\frac{1}{4}\sum_{\beta \in \mathrm{occ},\sigma}\int_{0}^{2\pi}\frac{dk}{2\pi} \left.\langle u^{+}_{\beta\sigma}|\bm{\tau}_z| u_{\beta\sigma}^{+}\rangle\right|_{0}^{\xi_f}.
\end{align}
The quantity $\Delta \mathcal{P}_0^{+}(\xi_f)$ has a direct interpretation in terms of the intracell contribution to the polarization discussed in Ref.~\cite{Watanabe2018}. This contribution is obtained by weighting the position of each orbital within the unit cell by its occupation. In the $+$ convention, it reads
\begin{align}
\notag
 \mathcal{P}_0^{+}(\xi) =& \frac{1}{L_s} \sum_{\beta \in \mathrm{occ},\sigma}\int_0^{2\pi}\frac{dk}{2\pi}\left[x_A^{+} |u_{\beta\sigma}^{+,A}(k,\xi)|^2\right.\\
 \quad & + \left.x_B^{+}|u_{\beta\sigma}^{+,B}(k,\xi)|^2\right],
 \end{align}
 where $x^{+}_{A/B}$ denote the positions of the two inequivalent orbitals ($A/B$). The components of the Bloch eigenstate in the $(A,B)$ basis are defined by $|u_{\beta\sigma}^{+}\rangle = (u_{\beta\sigma}^{+,A}\quad u_{\beta\sigma}^{+B})^{T}$. Although the absolute value of $\mathcal{P}_0^{+}(\xi)$ depends on the choice of spatial origin, its change is origin independent and depends only on the relative orbital position, $x_A^{+}-x_B^{+}=-L_s/2$. One thus finds
 \begin{align}
    \mathcal{P}_0^{+}(\xi_f)-\mathcal{P}_0^{+}(0)=& \Delta\mathcal{P}_0^{+}(\xi_f),
 \end{align}
 as defined in Eq.~\eqref{intra_cell_diffP}.

 The decomposition in Eq.~\eqref{seam_polarizations} makes explicit the distinction introduced in Ref.~\cite{Watanabe2018} between the seam-dependent polarization and the conventional definition of bulk polarization. In particular, the partial-cycle St\v{r}eda responses $Q^{\pm}(\xi_f)=\Delta\mathcal{P}^{\pm}(\xi_f)$ depend on the choice of unit-cell boundary, since they measure the charge transported across the corresponding seam. Their difference isolates the change in the intracell dipole contribution, while their average, $\overline{Q}(\xi_f)=(Q^{+}(\xi_f)+Q^{-}(\xi_f))/2=\Delta\mathcal{P}(\xi_f)$, gives the polarization change associated with the averaged current through the two seams. This quantity is independent of the unit-cell convention and coincides with the conventional bulk polarization change~\cite{KingSmith1993,Resta1998}. This identification is further supported by Fig.~\ref{fig_cell_resolved_polarizations}$\mathrm{(a)}$, where $\overline{Q}(\xi_f)$ obtained from the St\v{r}eda response agrees remarkably well with the global polarization change calculated for an open system, after removing the boundary-induced jumps.

\section{Gradient expansion of the cell-resolved Luttinger constituents}\label{app_expansion_Luttinger_terms}

In this appendix we derive the expressions for $Q_1$ and $\Delta Q_1$ underlying Eqs.~\eqref{Streda_n1} and~\eqref{DeltaN3} of the main text.  In terms of Wigner transforms, the Luttinger constituents of Eq.~\eqref{Luttinger_constituents} read
\begin{align}
\notag
   n_1^{\mathrm{cell}}(R,\xi)=&-\!\!\int\!\!\!\!\!\int\!\!\frac{dk dz}{(2\pi)^2 L_s i} e^{z0^{+}}\textrm{tr}\Big[ \Big(z\bm{\mathrm{I}}-\widetilde{\bm{h}}-\widetilde{\bm{\Sigma}}\Big)\!\star\!\partial_z\widetilde{\bm{\mathrm{G}}}\Big]\\
    \notag
    \Delta n_1^{\mathrm{cell}}(R,\xi)=&\!\!\int\!\!\!\!\!\int\!\!\frac{dk dz}{(2\pi)^2 L_s i} e^{z0^{+}}\!\textrm{tr}[\partial_z\widetilde{\bm{\Sigma}}\star\widetilde{\bm{\mathrm{G}}}],\\
    \label{Luttinger_decomposition_Wigner}
\end{align}
 For compactness, we have suppressed the arguments of the Wigner transformed quantities. In particular $\widetilde{\bm{\mathrm{G}}}$ and $\widetilde{\bm{\Sigma}}$ depend on $(k,X,\xi,z)$, while $\widetilde{\bm{h}}$ depends on $(k,X,\xi)$. The star product acts on the variables $(k,X)$, and the resulting expressions are then evaluated at $X=R$.
We also define the frozen Luttinger count and Luttinger integral densities, computed with the zeroth order quantities evaluated at $X=R$:
\begin{align}
n_{\mathrm{fr},1}^{\mathrm{cell}}(R,\xi) =& -\!\!\!\int\!\!\!\!\!\!\int\!\!\frac{d k dz e^{z0^{+}}}{L_s(2\pi)^2 i }\textrm{tr}\left[\left(\widetilde{\bm{\mathrm{G}}}^{(0)}\right)^{-1}\!\!\!\!\partial_z\widetilde{\bm{\mathrm{G}}}^{(0)}\right]
   \label{frozen_Luttinger_count}\\ 
    \Delta n_{\mathrm{fr},1}^{\mathrm{cell}}(R,\xi) =& \int\!\!\!\!\!\!\int\!\!\frac{d k dz e^{z0^{+}}}{L_s(2\pi)^2 i }\textrm{tr}[\partial_z\widetilde{\bm{\Sigma}}^{(0)}\widetilde{\bm{\mathrm{G}}}^{(0)}].
  \label{frozen_Luttinger_integral}
\end{align}

Expanding the Luttinger count in Eq.~\eqref{Luttinger_decomposition_Wigner} to first order in gradients gives
\begin{widetext}
\begin{align}
\notag
    n_1^{\mathrm{cell}}(R,\xi) =& n^{\mathrm{cell}}_{\mathrm{fr},1}(R,\xi) +  \alpha\!\!\int\!\!\!\!\!\int\!\!\frac{dk dz}{8\pi^2}e^{z0^{+}}\mathrm{tr}\left[\frac{\partial(\widetilde{\bm{\mathrm{G}}}^{(0)})^{-1}}{\partial \xi} \frac{\partial^2 \widetilde{\bm{\mathrm{G}}}^{(0)}}{\partial k \partial z}-\frac{\partial(\widetilde{\bm{\mathrm{G}}}^{(0)})^{-1}}{\partial k} \frac{\partial^2 \widetilde{\bm{\mathrm{G}}}^{(0)}}{\partial \xi \partial z}\right]\\
    & +\int\!\!\!\!\!\int\!\!\frac{dk dz}{(2\pi)^2 L_s i}e^{z0^{+}}\mathrm{tr}\left[\widetilde{\bm{\Sigma}}^{(1)}\frac{\partial \widetilde{\bm{\mathrm{G}}}^{(0)}}{\partial z}\right]-\int\!\!\!\!\!\int\!\!\frac{dk dz}{(2\pi)^2 L_s i}e^{z0^{+}}\mathrm{tr}\left[\left(\widetilde{\bm{\mathrm{G}}}^{(0)}\right)^{-1}\frac{\partial \widetilde{\bm{\mathrm{G}}}^{(1)}}{\partial z}\right].
    \label{n1_grad}
\end{align}
\end{widetext}
 The first term of Eq.~\eqref{n1_grad} is the frozen Luttinger count defined in Eq.~\eqref{frozen_Luttinger_count}. The second term arises from the first-order Moyal product, where we have used that $\partial_{X} = -L_s \alpha \partial_{\xi}$ [Eq.~\eqref{deriv}], and the last two terms arise from the first-order corrections to the self-energy and to the Green's function. Taking the $\alpha$-derivative of Eq.~\eqref{n1_grad}, inserting the expression for $\widetilde{\bm{\mathrm{G}}}^{(1)}$  [Eq.~\eqref{G1}], and evaluating the result at $\alpha=0$, we obtain
\begin{widetext}
    \begin{align}
    \notag
        \left.\frac{\partial n_1^{\mathrm{cell}}(R,\xi)}{\partial \alpha}\right|_{\alpha=0} =& \left.\frac{\partial n_{\mathrm{fr},1}^{\mathrm{cell}}(R,\xi)}{\partial \alpha}\right|_{\alpha=0} + \int\!\!\!\!\!\int\!\!\frac{dk dz}{8\pi^2}e^{z0^{+}}\mathrm{tr}\left[\frac{\partial\bm{\mathrm{G}}^{-1}}{\partial \xi} \frac{\partial^2 \bm{\mathrm{G}}}{\partial k \partial z}-\frac{\partial\bm{\mathrm{G}}^{-1}}{\partial k} \frac{\partial^2 \bm{\mathrm{G}}}{\partial \xi \partial z}\right]\\
        &-\int\!\!\!\!\!\int\!\!\frac{dk dz}{(2\pi)^2 L_s i}e^{z0^{+}}\frac{\partial}{\partial z}\mathrm{tr}\left[\left.\frac{\partial \widetilde{\bm{\Sigma}}^{(1)}}{\partial \alpha}\right|_{\alpha=0}\!\!\!\!\!\!\bm{\mathrm{G}}\right]-\int\!\!\!\!\!\int\!\!\frac{dk dz}{8\pi^2}e^{z0^{+}}\mathrm{tr}\left[\bm{\mathrm{G}}^{-1}\frac{\partial \bm{\mathrm{G}}}{\partial z}\frac{\partial \bm{\mathrm{G}}^{-1}}{\partial \xi}\frac{\partial \bm{\mathrm{G}}}{\partial k}-(\xi \leftrightarrow k)\right],
        \label{n1_alpha_deriv}
    \end{align}
\end{widetext}
where $\bm{\mathrm{G}} \equiv \bm{\mathrm{G}}(k,\xi,z)$ is the Bloch representation of the Green's function at $\alpha=0$ [Eq.~\eqref{Bloch_rep}]. To arrive at Eq.~\eqref{n1_alpha_deriv} we have used the cyclic property of the trace and the identity $\partial_{\lambda}\bm{\mathrm{G}} = -\bm{\mathrm{G}}(\partial_{\lambda}\bm{\mathrm{G}}^{-1})\bm{\mathrm{G}}$, valid for any parameter $\lambda$. In particular, the self-energy contribution in Eq.~\eqref{n1_grad} combines with the term $\widetilde{\bm{\mathrm{G}}}^{(0)}\widetilde{\Sigma}^{(1)}\widetilde{\bm{\mathrm{G}}}^{(0)}$ of Eq.~\eqref{G1} into a total frequency derivative, while the Moyal term of Eq.~\eqref{G1} yields the last term of Eq.~\eqref{n1_alpha_deriv}.

The integrand of the second term on the right-hand side of Eq.~\eqref{n1_alpha_deriv} is a difference of total derivatives in $k$ and $\xi$,
\begin{align}
\notag
    \mathrm{tr}\left[\frac{\partial\bm{\mathrm{G}}^{-1}}{\partial \xi} \frac{\partial^2 \bm{\mathrm{G}}}{\partial k \partial z}-\frac{\partial\bm{\mathrm{G}}^{-1}}{\partial k} \frac{\partial^2 \bm{\mathrm{G}}}{\partial \xi \partial z}\right] =& \frac{\partial}{\partial k} \mathrm{tr}\left[\frac{\partial\bm{\mathrm{G}}^{-1}}{\partial \xi} \frac{\partial \bm{\mathrm{G}}}{ \partial z}\right]\\
    &-\frac{\partial}{\partial \xi}\mathrm{tr}\left[\frac{\partial\bm{\mathrm{G}}^{-1}}{\partial k} \frac{\partial \bm{\mathrm{G}}}{\partial z}\right]
    \label{total_derivs}
\end{align}
and therefore vanishes upon integration over the Brillouin zone and over a complete cycle, by periodicity.  The third term on the right-hand side of Eq.~\eqref{n1_alpha_deriv} is the integral of a total frequency derivative along a line parallel to the imaginary axis and becomes the boundary contribution evaluated at $z=\mu+i 0^{+}$ in Eq.~\eqref{Streda_n1}. Finally, the last term in Eq.~\eqref{n1_alpha_deriv}, integrated over $\xi$, can be identified with the Green's function invariant $N_3[\bm{\mathrm{G}}]$ defined in Eq.~\eqref{N3}. Integrating Eq.~\eqref{n1_alpha_deriv} over a complete cycle, we thus obtain $Q_1 = N_3[\bm{\mathrm{G}}] + Q_1^{\mathrm{fr}} + Q_1^{\mathrm{bd}}$, which is Eq.~\eqref{Streda_n1} in the main text, with $Q_1^{\mathrm{fr}}$ and $Q_1^{\mathrm{bd}}$ defined in Eqs.~\eqref{Q1_fr} and~\eqref{Q1_bd}, respectively.

A similar manipulation applies to the Luttinger integral contribution in Eq.~\eqref{Luttinger_decomposition_Wigner}. Expanding it to first order in gradients and taking the $\alpha$ derivative evaluated at $\alpha=0$ leads to
\begin{widetext}
    \begin{align}
    \notag
    \left.\frac{\partial \Delta  n_1^{\mathrm{cell}}(R,\xi)}{\partial \alpha}\right|_{\alpha=0} =& \left.\frac{\partial \Delta  n_{\mathrm{fr},1}^{\mathrm{cell}}(R,\xi)}{\partial \alpha}\right|_{\alpha=0} -\!\!\int\!\!\!\!\!\int\!\!\frac{dk dz}{8\pi^2}e^{z0^{+}}\mathrm{tr}\left[\frac{\partial^2 \bm{\Sigma}}{\partial \xi \partial z}\frac{\partial \bm{\mathrm{G}}}{\partial k}-\frac{\partial^2 \bm{\Sigma}}{\partial k \partial z}\frac{\partial \bm{\mathrm{G}}}{\partial \xi}\right]\\
    &+\int\!\!\!\!\!\int\!\!\frac{dk dz}{(2\pi)^2 L_s i}e^{z0^{+}}\mathrm{tr}\left.\left[\frac{\partial^2 \widetilde{\bm{\Sigma}}^{(1)}}{\partial \alpha\partial z}\bm{\mathrm{G}} + \frac{\partial \bm{\Sigma}}{\partial z}\frac{\partial\widetilde{\bm{\mathrm{G}}}^{(1)}}{\partial \alpha}\right]\right|_{\alpha=0},
    \label{deltan1_alpha_deriv}
\end{align}
\end{widetext}
where $\bm{\Sigma}$ and $\bm{\mathrm{G}}$ denote the Bloch representations of the self-energy and Green's function at $\alpha=0$. The first term is the response of the frozen Luttinger integral, defined in Eq.~\eqref{frozen_Luttinger_integral}. The second term arises from the first-order Moyal product using Eq.~\eqref{deriv}, and the last two terms from the first-order corrections to the self-energy and to the Green's function. As in Eq.~\eqref{total_derivs}, the integrand of the Moyal term is a difference of total derivatives
\begin{align}
\notag
    \mathrm{tr}\left[\frac{\partial^2 \bm{\Sigma}}{\partial \xi \partial z}\frac{\partial \bm{\mathrm{G}}}{\partial k}-\frac{\partial^2 \bm{\Sigma}}{\partial k \partial z}\frac{\partial \bm{\mathrm{G}}}{\partial \xi}\right] =& \frac{\partial}{\partial \xi}\mathrm{tr}\left[\frac{\partial\bm{\Sigma}}{ \partial z}\frac{\partial \bm{\mathrm{G}}}{\partial k}\right]\\
    &-\frac{\partial}{\partial k}\mathrm{tr}\left[\frac{\partial\bm{\Sigma}}{ \partial z}\frac{\partial \bm{\mathrm{G}}}{\partial \xi}\right],
\end{align}
and therefore vanishes upon integration over the Brillouin zone and over a complete cycle.
Integrating Eq.~\eqref{deltan1_alpha_deriv} over the $2\pi$ pumping cycle then yields 
\begin{align}
\notag
    \Delta Q_1 =& \!\!\int_0^{2\pi}\!\!\!d\xi \left.\frac{\partial \Delta n_{\mathrm{fr},1}^{\mathrm{cell}}(R,\xi)}{\partial \alpha}\right|_{\alpha=0}\\
    \notag
     +&\!\!\!\int_0^{2\pi}\!\!\!\!d\xi\!\!\int\!\!\!\!\!\int\!\!\frac{d kdze^{z0^{+}}}{(2\pi)^2 L_s  i} \,\textrm{tr}\left[\frac{\partial^2 \widetilde{\bm{\Sigma}}^{(1)}}{\partial \alpha\partial z}\bm{\mathrm{G}} + \frac{\partial \bm{\Sigma}^{}}{ \partial z}\frac{\partial \widetilde{\bm{\mathrm{G}}}^{(1)}}{\partial \alpha}\right]\Bigg\rvert_{\alpha=0}\\
    =& \int_0^{2\pi}\!\!\!\!d\xi\!\!\int\!\!\!\!\!\int\!\!\frac{d kdze^{z0^{+}}}{(2\pi)^2 L_s  i} \,\frac{\partial}{\partial \alpha}\textrm{tr}\left[\frac{\partial \widetilde{\bm{\Sigma}}}{\partial z} \widetilde{\bm{\mathrm{G}}}\right]\Bigg\rvert_{\alpha=0}.
    \label{streda_Luttinger_integral}
\end{align}

\section{St\v{r}eda marker at finite $\alpha$} \label{ap:alpha}
 The markers in Sec.~\ref{SecIII} were obtained at finite $\alpha$ using the symmetric difference 
\begin{equation}
 \mathcal{C}^{\mathrm{cell}}_\alpha(R)=\int_0^{2\pi}\!d\xi\,
 \frac{n^{\mathrm{cell}}(R,\xi,+\alpha)-n^{\mathrm{cell}}(R,\xi,-\alpha)}
      {2\alpha},
\label{eq:fa-estimator}
\end{equation}
instead of the derivative of Eq.~\eqref{local_Streda}. Here $n^{\mathrm{cell}}(R,\xi,\alpha)$ is the cell-averaged ground-state density, and the integrand is the centered difference approximation of its derivative with respect to $\alpha$. 
The derivative in Eq.~\eqref{local_Streda} is recovered by taking  $\alpha\to 0$ at fixed $N$. However, as we discuss below, the subsequent extrapolation of the marker to the thermodynamic limit then suffers from very slow finite-size convergence. In this appendix, we analyze how a finite $\alpha$ cuts off this behavior by confining the nearly critical spin response to a finite region around each dimerization node. We estimate the width $L_{\alpha}$ of this region
and use it to assess the chain length $N$ needed, at fixed $\alpha$, for the marker of Eq.~\eqref{eq:fa-estimator} evaluated at the central cell, $\mathcal{C}(R_{N/2})$, to converge to its quantized value $\mathcal{C}_q$.  

We focus on the Mott insulator regime $U>U_s$ and first consider a uniform chain ($\alpha=0$), at $\xi=\pi/2$ and $3\pi/2$, where the dimerization vanishes and, for $\Delta_0=0$, $\Delta=\pm\Delta_p$.
In the strong-coupling limit, the low-energy sector is described by a Heisenberg chain~\cite{Aligia2004,Nagaosa1986}: 
\begin{equation}
    H_{\rm HM}=I_{\rm eff} \sum_{j}\left(\mathbf{S}_j\cdot {\mathbf S}_{j+1} -\tfrac{1}{4}\right), \quad I_{\rm eff}= \frac{4J^2 U}{U^2-4\Delta_p^2} ,
    \label{eq:Heisenberg}
\end{equation}
whose elementary excitations are gapless spinons with a linear dispersion at low energies and velocity $v_s=\frac{\pi I_{\rm eff}}{2}$.
A dimerization $\delta$ makes the exchange interaction alternate as $I_{\rm eff}(1\pm 2\delta/J)$ on the bonds with hopping $J\pm \delta$, to first order in $\delta/J$. This opens a spin gap \cite{Cross1979,Orignac2004}
\begin{equation}\label{eq:spingap}
    E_s\simeq  1.723\,I_{\rm eff} |2\delta/J|^{2/3},
\end{equation}
up to logarithmic corrections.
As the occupation of a site depends on the spin correlations on adjacent bonds~\cite{Aligia2004}, the spin response at small $|\delta|$ is transmitted to the density. For $\alpha\to 0$, the integrand of Eq.~\eqref{eq:fa-estimator} develops increasingly narrow and pronounced peaks around $\xi=\pi/2$ and $3\pi/2$ as the system size $N$ increases, resulting in slow convergence of the marker.

\begin{figure}[t]
\centering
\includegraphics[width=0.9\columnwidth]{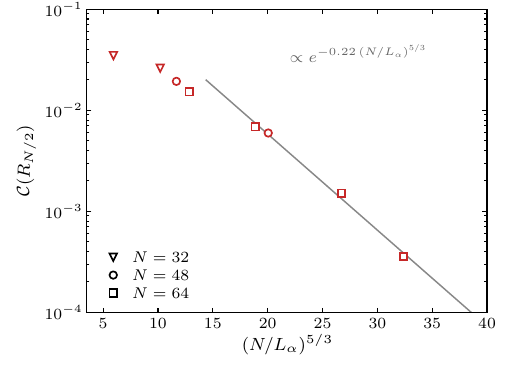}
\caption{Marker of the central cell, $\mathcal{C}(R_{N/2})$, for $U=5J$ and several chain lengths and gradients, $2.8\times10^{-3}\le\alpha\le1.125\times10^{-2}$, as a function of $(N/L_\alpha)^{5/3}$, with $L_\alpha=(J/\delta_p)^{2/5}\alpha^{-2/5}$. 
The gray line is a fit of the form $\exp[-\kappa\,(N/L_\alpha)^{5/3}]$ to the points with $(N/L_\alpha)^{5/3}>18$, with $\kappa=0.22$. Other parameters as in Fig.~\ref{RM_benchmark}.
} 
\label{fig:app_marker_scaling}
\end{figure}
At finite $\alpha$, the dimerization $\delta_{j+1/2}$ in Eq.~\eqref{twisted_RM} vanishes at isolated nodes satisfying $\xi - \alpha(j-j_0+1/2)=\pi/2$ or $3\pi/2$. For $\alpha N< \pi$, the chain contains at most one such node for a given value of $\xi$, at a position $j^\star(\xi)+1/2$ that moves along the chain as $\xi$ is varied.
Close to the node, $\delta\simeq \pm \delta_p \,\alpha\,(j-j^\star)$, with the $+$ sign for the node at $\pi/2$ and the $-$ sign for the one at $3\pi/2$. The corresponding local spin gap, estimated from  Eq.~\eqref{eq:spingap}, is
\begin{equation}\label{eq:local-gap}
    E_s(j)\simeq 1.723\, I_{\rm eff} (2\alpha \,\delta_p|j-j^\star|/J)^{2/3}.
\end{equation}
The gap grows with the distance to the node and confines the low-energy spin excitations close to it. We estimate the size $L_\alpha$ of this region by equating the finite-size level spacing of a critical chain of length $L_\alpha$ to the local spin gap at a distance $L_\alpha$ from the node, $v_s \frac{\pi}{L_\alpha} \sim E_s(j^\star+L_\alpha)$, which results in
\begin{equation}
    L_\alpha = c\, (J/\delta_p)^{2/5} \alpha^{-2/5}
\end{equation}
with $c$ a constant of order $1$. The nearly critical spin response is therefore that of a chain of effective length $L_\alpha$, instead of $N$, which cuts off the growth of the peak in the marker integrand with the chain length. 
The same condition $v_s/E_s\sim|j-j^\star|$ marks the distance beyond which the dimerization varies slowly on the scale of the local correlation length $v_s/E_s$ and Eq.~\eqref{eq:local-gap} applies.
For $\delta_p=0.5J$, $\alpha=5\times10^{-3}$,  $L_\alpha\simeq11\,c$ sites. In the following we evaluate $L_\alpha$ using $c=1$.

For the linear dispersion of the spinons, the gap enters as a mass term, and the resulting dispersion is $\epsilon^2 \sim (v_s q)^2 + E_s(j)^2$. 
The corresponding effective Schr\"odinger equation with eigenvalue $\epsilon^2$ has a confining potential that grows with the distance to the node as $E_s(j)^2\propto |j-j^\star|^{4/3}$.
Using the WKB approximation deep in the classically forbidden region $x=|j-j^\star|\gg L_\alpha$, with $\epsilon \ll E_s(j)$, we find that the obtained evanescent wave function decays as $\exp(- \kappa^\prime  (x/L_\alpha)^{5/3})$, with $\kappa^\prime$ of order one, i.e., faster than exponentially.

Since the density response couples to the spin sector, this confinement suppresses the sensitivity of the central cell marker to the boundaries as the chain length increases. Although the WKB decay does not directly determine the finite-size scaling of the marker, it motivates an ansatz of the form
\begin{equation}\label{eq:scaling}
    |\mathcal{C}_\alpha^{\rm cell}(R_{N/2})-\mathcal{C}_q|\propto \exp(- \kappa  (N/L_\alpha)^{5/3}),
\end{equation}
for the central-cell marker in the single-node regime, $L_\alpha\ll N<\pi/\alpha$, where $\mathcal{C}_q$ is the quantized value of the marker and $\kappa$ is a constant of order one. Figure~\ref{fig:app_marker_scaling} compares this ansatz with the markers obtained for several chain lengths and gradients.
In the Mott regime ($U=5J>U_s$), the convergence to $\mathcal{C}_q=0$ is consistent with the $L_\alpha$ scaling and the faster-than-exponential behavior of  Eq.~\eqref{eq:scaling}.

\end{document}